\documentclass[10pt,twocolumn,letterpaper]{article}

\ifdefined\pdfminorversion
\fi
\usepackage[pagenumbers]{cvpr}
\usepackage{microtype}
\usepackage{cuted}

\definecolor{cvprblue}{rgb}{0.21,0.49,0.74}
\usepackage[breaklinks,colorlinks,allcolors=cvprblue]{hyperref}

\hypersetup{
    pdftitle={VLTF: Learning Transfer Functions from Volumes and Language},
    pdfauthor={Qibiao Li, Yuxuan Wang, Jingyu Wu, Hongbo Gao, Ligang Liu, Youcheng Cai}
}

\title{VLTF: Learning Transfer Functions from Volumes and Language}

\author{
    Qibiao Li\textsuperscript{1}\quad
    Yuxuan Wang\textsuperscript{1}\quad
    Jingyu Wu\textsuperscript{1}\quad
    Hongbo Gao\textsuperscript{1,2}\quad
    Ligang Liu\textsuperscript{1}\quad
    Youcheng Cai\textsuperscript{1,}\thanks{Corresponding author.}\\[4pt]
    {\normalsize \textsuperscript{1}University of Science and Technology of China}\qquad
    {\normalsize \textsuperscript{2}Nanyang Technological University}\\[3pt]
    {\small\ttfamily \{lqb7,wang42,andyng\}@mail.ustc.edu.cn\quad
    \{ghb48,lgliu,caiyoucheng\}@ustc.edu.cn}\\[3pt]
    {\normalsize\url{https://loveof1ife7.github.io/vltf-project/}}
}

\begin{document}
\maketitle
\vspace{-28pt}

\begin{strip}
    \centering
    \includegraphics[width=\linewidth]{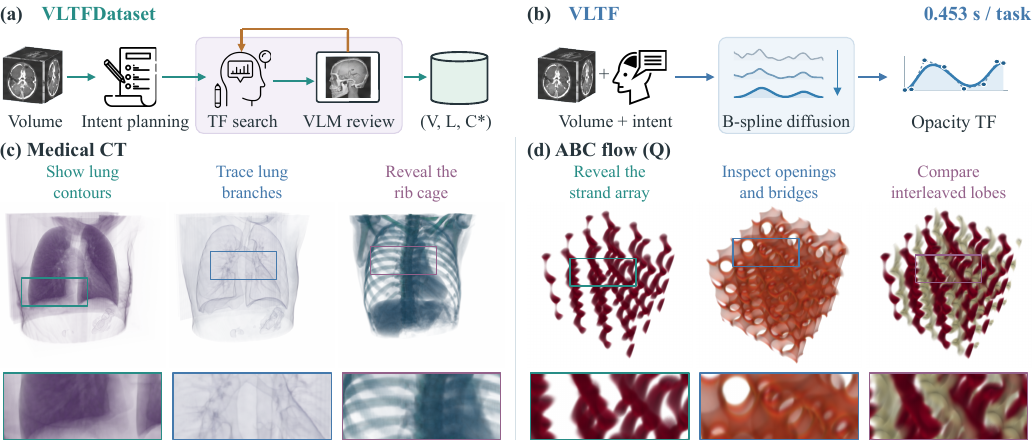}
    \captionsetup{hypcap=false}
    \captionof{figure}{\textbf{From agentic TF design to intent-conditioned generation.}
    (a) VLTFDataset is built offline by automatically proposing intents and searching for matching TFs.
    (b) VLTF generates opacity TFs from volumes and language intents via B-spline diffusion.
    (c) Intent-aligned TFs selectively reveal target anatomy in medical CT.
    (d) Intent-aligned TFs highlight the requested structures in ABC flow.}
    \captionsetup{hypcap=true}
    \label{fig:teaser}
\end{strip}

\begin{abstract}
Transfer functions (TFs) determine which structures become visible in direct volume rendering.
Designing them for specific observation goals requires balancing target visibility, surrounding context, and occlusion through iterative adjustment and visual assessment.
Agentic systems automate this process but require repeated rendering and multimodal model calls, increasing latency and token consumption.
We present VLTF, a conditional diffusion model that generates TFs from volumes and natural-language intents.
To address the scarcity of paired supervision, we construct VLTFDataset through offline intent planning, agentic TF search, and vision--language review.
VLTF jointly generates a compact set of B-spline coefficients conditioned on spatial, histogram, and language features, yielding continuous opacity TFs.
Histogram--Coefficient Alignment links each coefficient to histogram statistics over its basis support, connecting volume content to scalar-domain parameters.
Experiments on medical and scientific volumes demonstrate intent-dependent visualization, with TF generation averaging 0.453\,s per task on a single A100 without online LLM calls.
\par\smallskip
\noindent\textnormal{\textbf{Keywords:} Direct volume rendering, transfer function design, language-guided visualization, conditional diffusion.}
\end{abstract}

\section{Introduction}
\label{sec:intro}

Direct volume rendering (DVR) supports medical imaging and scientific simulation by revealing internal structures in volumetric data~\cite{Levoy1988Display,Max1995Optical,Ljung2016Survey}.
Its transfer function (TF) maps data values to color and opacity, determining the visibility of target structures~\cite{Kniss2002Multidimensional,Correa2009Visibility}.
Different goals, such as inspecting lungs or ribs in the same CT scan, require different TFs~\cite{Weber2007Topology}.
Manual design involves laborious cycles of selecting scalar ranges, adjusting parameters, and inspecting renderings~\cite{Kindlmann1998SemiAutomatic,Kniss2002Multidimensional}.
Reducing this trial and error is non-trivial because suitable TFs must balance target visibility, surrounding context, and occlusion.

Existing efforts to simplify TF design span two broad categories: conventional TF design methods and agentic visualization systems~\cite{Ljung2016Survey,Pan2024DesignGalleries,Liu2024AVA,Ai2026NLI4VolVis,Biswas2026VizGenie}.
The first category uses multidimensional features, neighborhood statistics, or visibility measures to guide TF specification~\cite{Kindlmann1998SemiAutomatic,Kniss2002Multidimensional,Haidacher2010Statistical,Correa2009Visibility,Himmler2024Transmittance}.
DeepDVR learns from visual examples~\cite{Weiss2021DeepDVR}, DiffDVR fits TFs to reference images~\cite{Weiss2022DiffDVR}, and T2TF optimizes TFs through a text--image objective~\cite{Jeong2024T2TF}.
These methods still require users to express their goals through a selection space, reference examples, or a suitable scoring criterion~\cite{Kumar2024RadVolViz}.
Their effectiveness consequently depends on how well these inputs and objectives capture the structures and context of interest.
The second category delegates parameter proposal and visual assessment to language-model agents: ParaView-MCP couples tool use with viewport feedback~\cite{Liu2025ParaViewMCP}, while IntuiTF~\cite{Wang2025IntuiTF} combines evolutionary TF exploration with multimodal assessment of rendered candidates.
The resulting feedback guides subsequent parameter updates through an iterative loop of proposal, rendering, and review.
Although these systems reduce manual intervention, repeated rendering and multimodal model calls incur substantial latency and token consumption for each request.

This motivates a central question: \emph{Can a model learn from agentic TF design experience to predict a transfer function directly from a volume $V$ and a language intent $L$, without repeated rendering and multimodal assessment at test time?}
Addressing this question presents two challenges.
First, \textbf{dataset construction}: paired volume--language--TF data are scarce, and building such a dataset requires defining observation intents, designing suitable TFs, and verifying that the renderings match those intents.
Second, \textbf{model design}: observation intents describe structures and their spatial context within a volume, whereas TFs specify optical properties over the scalar domain.
The model must therefore bridge the spatial and scalar domains while incorporating the language intent to jointly predict transfer function parameters.

We construct \textbf{VLTFDataset}, comprising approximately 12K volume--language--TF triplets that associate volumetric data and natural-language observation intents with corresponding TFs.
Inspired by ParaView-MCP~\cite{Liu2025ParaViewMCP} and IntuiTF~\cite{Wang2025IntuiTF}, we develop an offline agentic pipeline that emulates expert TF adjustment.
For each volume, an agent examines the available evidence to formulate natural-language observation intents.
For each intent, the pipeline iteratively proposes candidate TFs, renders the volume, and uses a vision--language model (VLM) to evaluate how well the rendered structures match the intent.
The resulting feedback guides TF refinement and selection, converting costly agentic search into reusable supervision for learning TF prediction from volumes and language.

Building on this dataset, we introduce the Volume--Language--TF generation model \textbf{VLTF}, a conditional diffusion model that generates transfer functions from volumes and natural-language observation intents, as illustrated in \cref{fig:teaser}.
Inspired by diffusion-based action generation in vision--language--action models~\cite{Hou2025Dita}, we formulate TF prediction as conditional generation in coefficient space.
Specifically, \emph{Compact B-spline Representation} parameterizes each TF with a compact set of B-spline coefficients~\cite{deBoor2001Splines}.
The diffusion model operates on this low-dimensional coefficient vector, which is decoded through fixed B-spline basis functions into a continuous TF over the scalar domain.
\emph{Histogram--Coefficient Alignment} conditions the denoising of each coefficient on histogram statistics over its B-spline basis support, explicitly linking scalar-domain parameters to the corresponding voxel population in the input volume.
Experiments on medical and scientific volumes show that VLTF produces intent-aligned visualizations with efficient TF generation and no online LLM calls.

In summary, our contributions are:
\begin{itemize}
    \item We construct \textbf{VLTFDataset}, comprising approximately 12K volume--language--TF triplets, through an offline agentic pipeline that emulates expert TF adjustment.
    \item We propose \textbf{VLTF}, which, to our knowledge, is the first conditional diffusion model for transfer function generation conditioned jointly on volumes and natural-language observation intents. It combines \emph{Compact B-spline Representation} and \emph{Histogram--Coefficient Alignment} to jointly generate TF parameters without test-time agentic search.
\end{itemize}

\begin{figure*}[t]
    \centering
    \includegraphics[width=\textwidth]{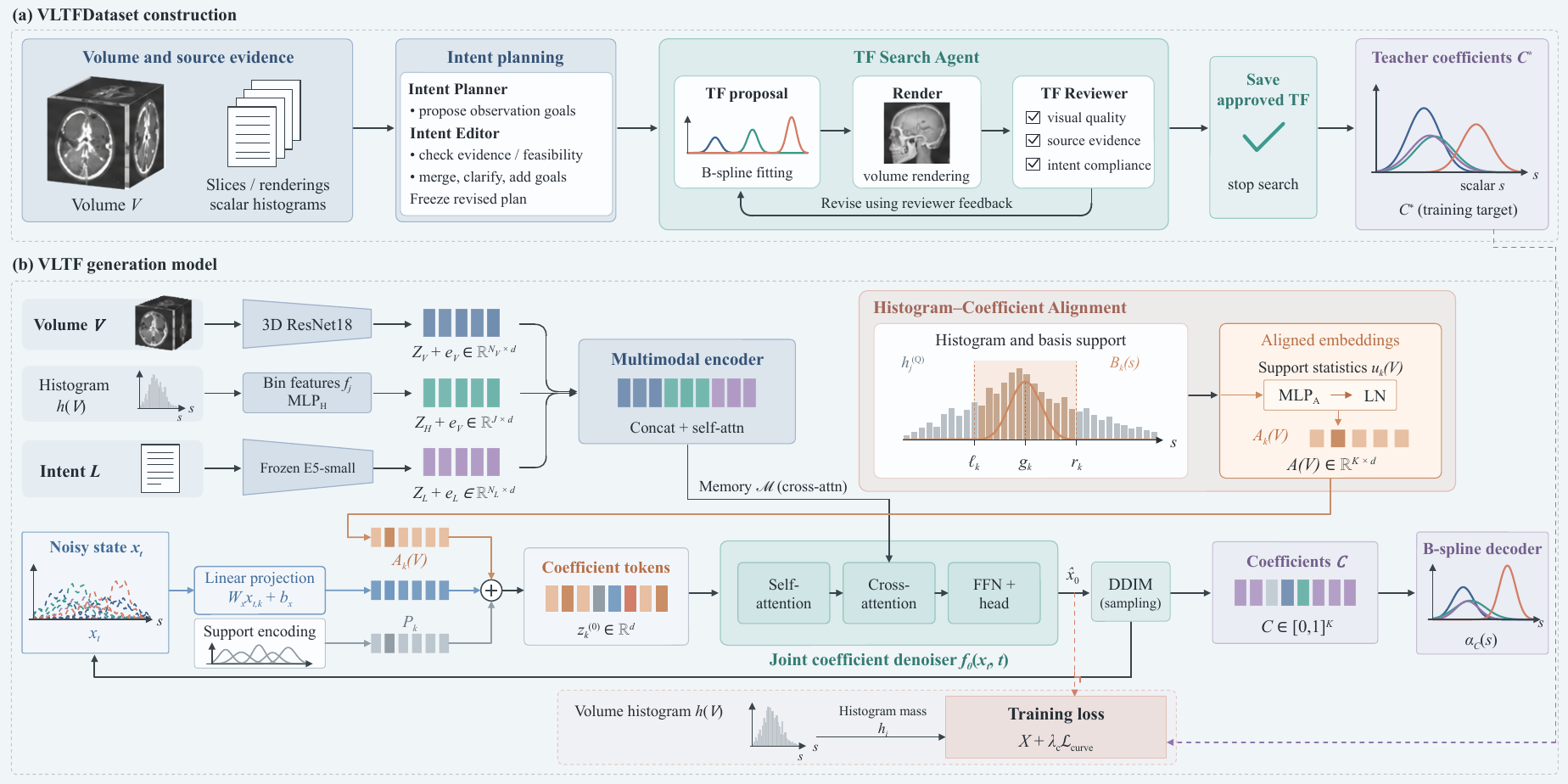}
    \caption{\textbf{Overview of our framework.}
    (a) \textbf{VLTFDataset construction.}
    The Intent Planner and Intent Editor formulate observation intents from volume evidence.
    The TF Search Agent iteratively proposes and renders TFs until the TF Reviewer approves the result, producing volume--intent--TF training triplets.
    (b) \textbf{VLTF generation model.}
    Spatial, histogram, and language tokens provide global context, while Histogram--Coefficient Alignment supplies each coefficient with local histogram statistics over its B-spline basis support.
    Conditional diffusion jointly generates coefficients that decode into a continuous opacity TF.
    Training uses coefficient and curve losses.}
    \label{fig:method_overview}
\end{figure*}

\section{Related Work}
\label{sec:related}

\subsection{Data-Driven TF Design}
Transfer function (TF) design has developed from scalar classification toward richer feature spaces~\cite{Ljung2016Survey}.
Boundary derivatives and neighborhood statistics support material discrimination~\cite{Kindlmann1998SemiAutomatic,Kniss2002Multidimensional,Haidacher2010Statistical}, while topology and isosurface geometry guide value selection and spatial partitioning~\cite{Takahashi2004Skeleton,Weber2007Topology,Wang2020Isovalue}.
Multivariate interfaces organize attribute combinations through projections and embeddings~\cite{Kumar2024RadVolViz,Yoo2025TwoLevel}, segmented-object attributes~\cite{Agus2022VolumePuzzle}, and joint histograms of complementary imaging modalities~\cite{Huang2025Bimodal}.
Spatial selection complements these interfaces: trait-induced merge trees organize features around attribute-space targets~\cite{Lei2025TraitDesign}, while Bhattacharyya flow isolates regions for separate local TFs~\cite{Jadhav2023Bhattacharyya}.

\subsection{Optimization-Based TF Design}
Objective-driven methods connect display parameters to image-space criteria.
Importance-driven rendering and visibility histograms make structural priorities and occlusion explicit~\cite{Viola2004Importance,Correa2009Visibility}, while transmittance-based energy minimization jointly optimizes spatial extinction and viewpoints~\cite{Himmler2024Transmittance}.
Gradient-based fitting recovers TFs from reference images~\cite{Weiss2022DiffDVR}, while background-aware color optimization adapts TFs to optical see-through displays~\cite{Boorboor2024VoxAR}.
These methods differ in their optimized variables and require an explicit objective or region specification.

\subsection{Learning-Based TF Design}
Learned feature mappings and contextual embeddings support volume classification~\cite{Weiss2021DeepDVR,He2023Voxel2vec}, while weakly supervised segmentation and pretrained vision features provide spatial selection cues~\cite{Nguyen2023NanoOtzi,Engel2025SegmentationTF}.
Differentiable design galleries learn an implicit TF space and recover explicit mappings from selected appearances~\cite{Pan2024DesignGalleries}.
Related appearance-editing methods use neural radiance fields or composable Gaussian scenes~\cite{Tang2025StyleRF,Tang2025IVRGS}.
VEG encodes scalar values in Gaussians to support TF changes after training~\cite{Dyken2026VEG}, while Render-FM predicts Gaussian scene parameters from CT using segmentation and TF priors~\cite{Gao2026RenderFM}.
These appearance models produce rendering representations; explicit TF prediction specifies the scalar-to-optical mapping itself.

\subsection{Language- and Agent-Guided TF Design}
Language-guided TF design couples semantic objectives to differentiable rendering~\cite{Jeong2024T2TF} or evolutionary search with multimodal large language model (MLLM) evaluation~\cite{Wang2025IntuiTF}.
Agentic visualization systems support iterative parameter adjustment through visual feedback and direct application control~\cite{Liu2024AVA,Liu2025ParaViewMCP}, with broader workflows adding tool generation~\cite{Biswas2026VizGenie}, human--agent coordination~\cite{Ai2026HiLSVA}, and inspectable declarative specifications~\cite{Ballantyne2026SIVA}.
Complementary approaches provide spatial control through MLLM-assisted classification for part-specific TFs~\cite{Jeong2026SemanticDecomposition} and language-driven editing of semantic or user-labeled components~\cite{Ai2026NLI4VolVis,Jeon2026SuperGaussian}.
VLTF uses offline search and review to construct TF teachers for learning a volume--language conditional diffusion model.
Inference samples an opacity function for the original scalar volume without repeating semantic search.

\section{Preliminaries}
\label{sec:prelim}

\paragraph{Direct volume rendering.}
Transfer functions map scalar values $s$ to RGB colors $c(s)$ and opacity $\alpha(s)$.
ParaView provides separate controls for the colormap and opacity mapping~\cite{ParaViewColorMapping}.
Direct volume rendering composites these samples along each viewing ray~\cite{Max1995Optical}:
\begin{equation}
    I = \sum_{j=1}^{N} T_j a_j c_j + T_{N+1}c_{\mathrm{bg}},
\label{eq:volume_compositing}
\end{equation}
where $a_j$ is opacity corrected for the sample distance, $c_j$ is color after shading, $T_j=\prod_{i<j}(1-a_i)$ is transmittance, and $c_{\mathrm{bg}}$ is the background color.

\paragraph{Conditional diffusion.}
Diffusion models learn to reverse a fixed Gaussian noising process~\cite{Ho2020DDPM}.
For a TF coefficient vector $C\in[0,1]^K$, we define the clean state $x_0=2C-1$ and its noisy state at time $t$ as
\begin{equation}
    x_t=\sqrt{\bar a_t}\,x_0+\sqrt{1-\bar a_t}\,\epsilon,
    \qquad \epsilon\sim\mathcal N(0,\mathbf I),
\label{eq:forward_diffusion}
\end{equation}
where $\bar a_t$ is fixed by the noise schedule.
Given conditions $y$ derived from the volume and language intent, the denoiser predicts the clean state $\hat x_0=f_\theta(x_t,t,y)$.
DDIM sampling starts from Gaussian noise and uses successive clean-state estimates to generate the coefficient vector~\cite{Song2021DDIM}.

\section{Method}
\label{sec:method}

\subsection{Overview}
\label{sec:framework}

Our approach comprises VLTFDataset and VLTF (\cref{fig:method_overview}).
VLTFDataset provides volume--language--TF training triplets constructed through an offline agentic pipeline that formulates observation intents and searches for corresponding TFs through rendering and VLM review (\cref{sec:agentic_teachers}).
VLTF encodes the volume, scalar histogram, and intent into spatial, histogram, and language tokens, then fuses them into global context with a Transformer encoder.
Histogram--Coefficient Alignment provides local histogram features over each coefficient's B-spline support.
Conditioned on the fused memory and aligned histogram features, a diffusion Transformer~\cite{Peebles2023DiT} jointly denoises B-spline coefficients, which decode into a continuous opacity TF (\cref{sec:neural_generation}).

\subsection{VLTFDataset: Agentic Data Construction}
\label{sec:agentic_teachers}

We construct training triplets $(V,L,C^*)$, pairing a source volume $V$ and a language intent $L$ with accepted TF coefficients $C^*$ (\cref{fig:method_overview}a).
Data construction and neural generation use the same B-spline representation, defined in \cref{eq:tf_decoder}.

\paragraph{Observation Intent Generation.}
For each $V$, an \emph{Intent Planner} combines domain knowledge, volume slices, low-resolution diagnostic renderings, scalar histograms, and available segmentation to propose a draft set of natural-language intents.
Each intent specifies structures or phenomena to examine, such as anatomical relationships in CT or features in physical fields.
An \emph{Intent Editor} reviews the draft against the original evidence to remove or revise unsupported goals or those infeasible with a one-dimensional TF, merge redundant intents, clarify ambiguous targets, and add overlooked goals supported by evidence.
The resulting complete plan $\mathcal I(V)$ is frozen before costly TF search.

\paragraph{Agentic TF Search.}
For each $L\in\mathcal I(V)$, a \emph{TF Search Agent} proposes a candidate opacity curve, fits it to the shared B-spline representation, and renders the decoded TF from fixed design views.
Fitting before rendering ensures that the reviewed curve matches the representation used for training.
A separate \emph{TF Reviewer} judges whether the renderings clearly express the intent, using the source evidence to ground its assessment.
If so, the TF Search Agent stops searching for that intent, and the accepted coefficients $C^*$ form a training triplet $(V,L,C^*)$ added to VLTFDataset; otherwise, the reviewer's feedback guides subsequent proposals.

\begin{figure*}[t]
    \centering
    \includegraphics[width=\textwidth]{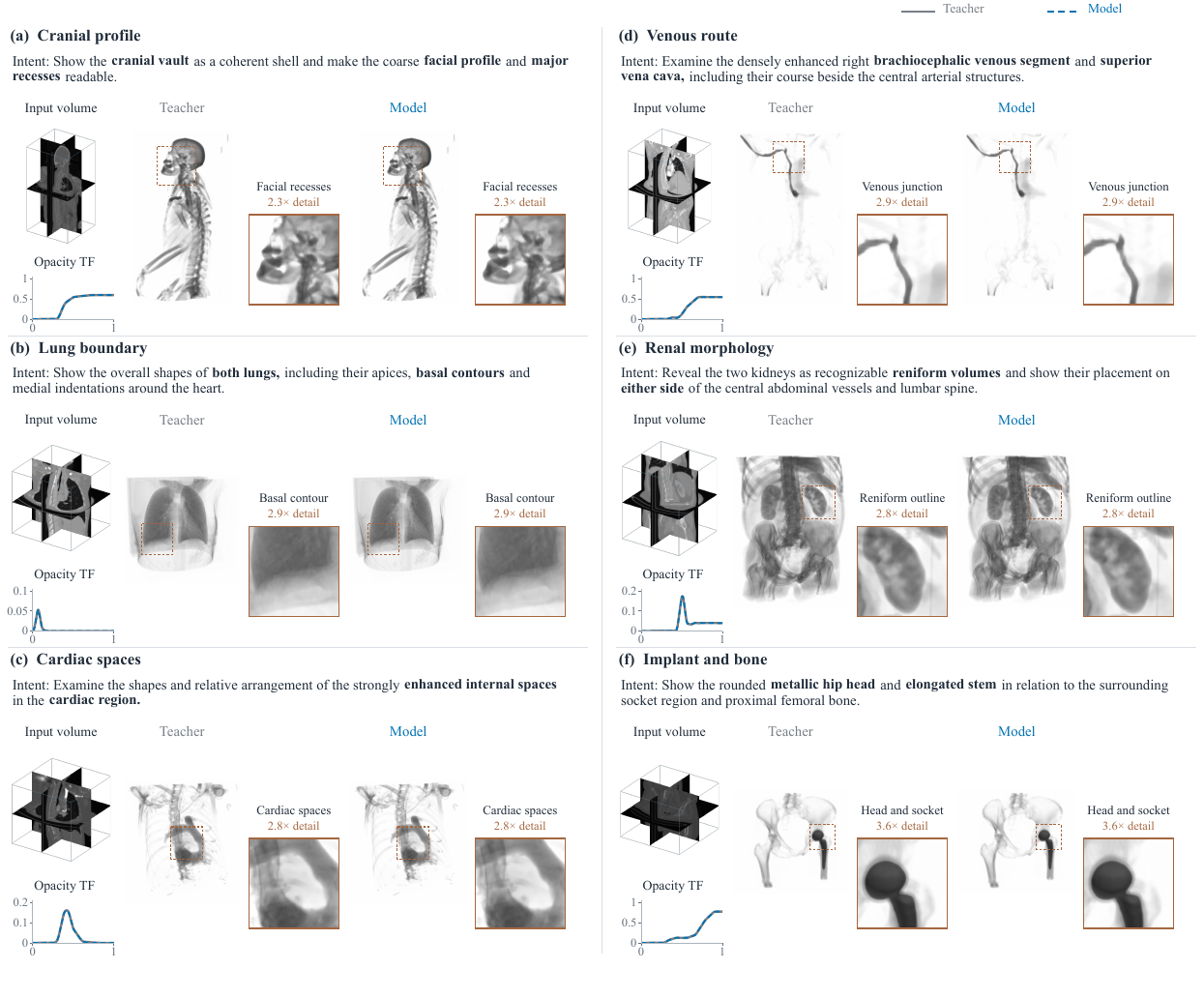}
    \caption{\textbf{Medical CT qualitative results on test scenes.}
    Observation intents cover cranial profile, lung boundaries, cardiac spaces, venous course, renal morphology, and hip implants.
    Each panel shows an input-volume schematic, teacher and VLTF renderings, matched detail crops, and opacity TFs (teacher: gray solid; VLTF: blue dashed).
    Dashed boxes mark the enlarged regions.}
    \label{fig:medical_ct_qualitative}
\end{figure*}

\subsection{VLTF: Conditional TF Generation}
\label{sec:neural_generation}

Given a normalized scalar volume $V:\Omega\to[0,1]$ and an intent $L$, we learn $p_\theta(C\mid V,L)$ over TF coefficients $C$.
To connect spatial structures and observation goals to the scalar-domain TF, we condition generation at two levels: fused spatial, histogram, and language features provide context for the whole TF, while histogram features associated with each basis support inform individual coefficients.

\paragraph{Compact B-spline Representation.}
Following ParaView~\cite{ParaViewColorMapping}, we optimize opacity to control structural visibility and specify color independently through a preset map.
We represent the opacity TF using $K$ B-spline coefficients:
\begin{equation}
    \alpha_C(s)=\sum_{k=0}^{K-1}B_k(s)C_k,
    \qquad C\in[0,1]^K.
    \label{eq:tf_decoder}
\end{equation}
Here, $k$ indexes the $K$ fixed B-spline basis functions $B_k$ and their corresponding coefficients $C_k$.
Each coefficient controls opacity within its basis support, establishing a local correspondence between model outputs and scalar intervals.

\paragraph{Multimodal Condition Encoding.}
We use a 3D ResNet18~\cite{He2016ResNet} to encode the volume into spatial tokens $Z_V$ and a frozen multilingual E5-small encoder~\cite{Wang2024MultilingualE5} to encode the intent into language tokens $Z_L$.
To explicitly expose the volume's scalar distribution, we construct a histogram token sequence $Z_H$ with one token per scalar bin.
We partition $[0,1]$ into $J$ uniform bins and normalize the valid-voxel counts as $h_j=n_j/\sum_{k=0}^{J-1}n_k$, where $n_j$ is the count in bin $j$.
A shared trainable MLP maps each bin's scalar position, log-scaled occupancy, and cumulative voxel fraction to a token:
\begin{equation}
\begin{aligned}
    f_j &= \left[\frac{j+0.5}{J},\;\log(1+Jh_j),\;
                  \sum_{k=0}^{j}h_k\right],\\
    Z_{H,j} &= \operatorname{MLP}_H(f_j),\quad j=0,\ldots,J-1.
\end{aligned}
    \label{eq:histogram_tokens}
\end{equation}
The resulting $J$ tokens encode where each bin lies in the scalar domain and how voxel mass is distributed across bins, complementing the spatial information in $Z_V$.

With all token sequences mapped to a shared feature dimension, we add learned modality embeddings and fuse the sequences with a Transformer encoder:
\begin{equation}
\begin{aligned}
    Y &= \operatorname{Concat}_{\mathrm{tok}}
        [Z_V+e_V,\;Z_H+e_V,\;Z_L+e_L],\\
    \mathcal M &= \operatorname{TransformerEnc}(Y).
\end{aligned}
    \label{eq:condition_memory}
\end{equation}
Spatial and histogram tokens share the volume-modality embedding $e_V$, while language tokens use $e_L$.
The resulting memory $\mathcal M$ provides global context for coefficient denoising through cross-attention.

\begin{figure*}[t]
    \centering
    \includegraphics[width=\textwidth]{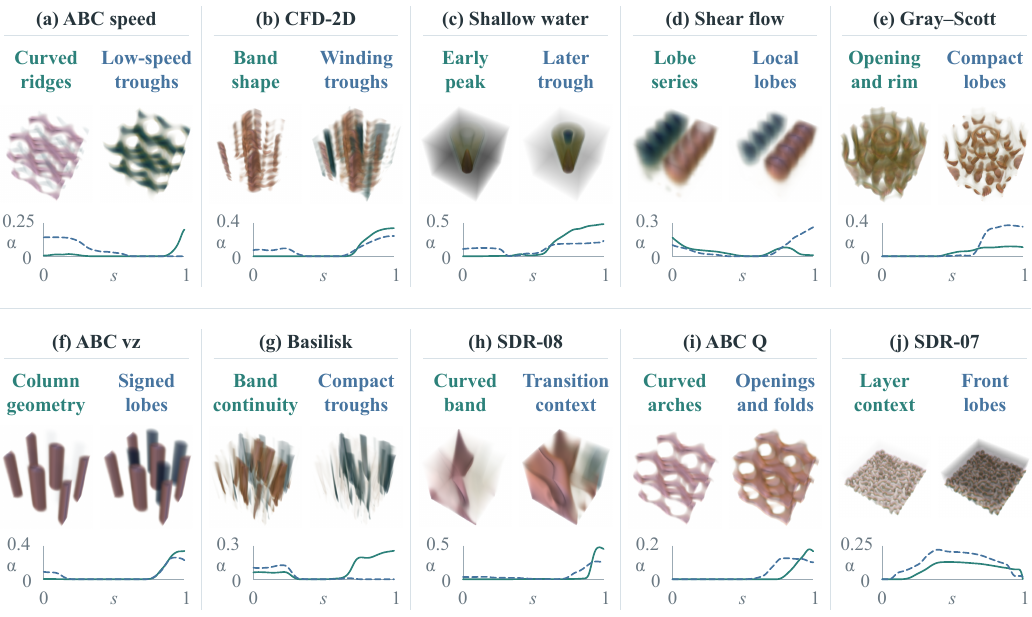}
    \caption{\textbf{Scientific volume qualitative results on test scenes.}
    Observation intents cover ridges, troughs, bands, lobes,
    and layered structures.
    Each panel shows VLTF renderings of the same volume under
    two intents, with the corresponding opacity TFs below
    (left: teal solid; right: blue dashed).
    Rendering settings are fixed within each pair.}
    \label{fig:scientific_multi_intent}
\end{figure*}

\paragraph{Histogram--Coefficient Alignment.}
The histogram tokens provide global distributional context through $\mathcal M$; we additionally link this information explicitly to individual coefficients through their basis supports.
Each $C_k$ controls opacity within $[\ell_k,r_k]\subseteq[0,1]$, where $\ell_k$ and $r_k$ are the left and right endpoints of the support of $B_k$.
We provide each coefficient with two complementary embeddings: $P_k$ identifies its scalar location, while $A_k(V)$ describes the corresponding distribution in the input volume.

We compute $P_k=\operatorname{MLP}_P([\ell_k,r_k,g_k])$, where $g_k$ is the Greville representative point of $B_k$ (Supplementary Material~\ref{supp:bspline_specification}).
For $A_k(V)$, we extract histogram statistics over the same support.
Let $h_j^{(Q)}$ be the voxel fraction in uniform bin $j$ of a separate $Q$-bin histogram, and $F_V$ its linearly interpolated cumulative distribution function (CDF).
The bin index is $b(s)=\min(\lfloor Qs\rfloor,Q-1)$ for scalar value $s\in[0,1]$.
The support mass $m_k=F_V(r_k)-F_V(\ell_k)$ estimates the voxel fraction in $[\ell_k,r_k]$.
We collect cumulative fractions, support mass, and local bin mass into $u_k(V)$ and compute the aligned embedding $A_k(V)$:
\begin{equation}
\begin{aligned}
    u_k(V)=\bigl[&F_V(\ell_k),F_V(r_k),F_V(g_k),\\
                &\log(1+32m_k),\log(1+Qh_{b(g_k)}^{(Q)})\bigr],\\
    A_k(V)&=\operatorname{LN}\!\left(\operatorname{MLP}_A(u_k(V))\right).
\end{aligned}
    \label{eq:aligned_histogram_embedding}
\end{equation}
Here, $\operatorname{MLP}_P$ and $\operatorname{MLP}_A$ have separate parameters, each shared across coefficients; $\operatorname{LN}$ denotes layer normalization.

We combine the noisy coefficient state with its position and distribution embeddings to form $z_k^{(0)}$, the input token for coefficient $k$ before the first Transformer block:
\begin{equation}
    z_k^{(0)}=W_xx_{t,k}+b_x+P_k+A_k(V),
    \label{eq:tf_token}
\end{equation}
where $x_{t,k}$ is the $k$th component of the noisy state at timestep $t$, and $W_x,b_x$ are a learned projection and bias.
For a fixed model, $P_k$ is shared across volumes, whereas $A_k(V)$ is computed for each input volume; both remain fixed throughout denoising.

\paragraph{Joint Coefficient Denoising.}
We adapt PixArt transformer blocks~\cite{Chen2023PixArt}
to jointly denoise the coefficient tokens.
Self-attention models dependencies among all coefficients,
including those with overlapping B-spline supports, while
cross-attention reads the fused volume, histogram, and intent
context from $\mathcal M$.
Following PixArt's adaLN-single design, timestep-dependent
adaptive normalization and residual gating modulate the
self-attention and feed-forward branches.
After timestep-conditioned output normalization, a shared
linear projection predicts the clean coefficient state:
\begin{equation}
    \hat x_0=f_\theta(x_t,t;\mathcal M,A(V)).
    \label{eq:conditional_denoiser}
\end{equation}
Here, $A(V)$ denotes the sequence of aligned embeddings $\{A_k(V)\}_{k=0}^{K-1}$.

\begin{figure*}[t]
    \centering
    \includegraphics[width=\textwidth]{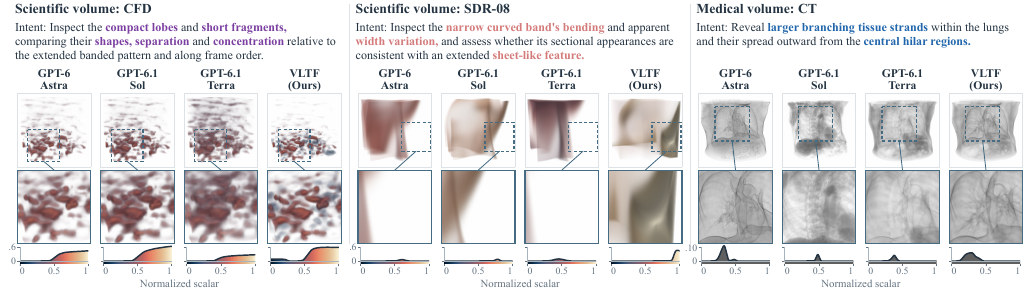}
    \caption{\textbf{Qualitative comparison of intent-aligned transfer function design.}
    Three GPT Agent baselines and VLTF are compared on CFD, SDR-08, and CT test scenes.
    Highlighted phrases indicate intent targets; dashed boxes mark shared regions enlarged below.
    VLTF more clearly exposes compact features in CFD, the curved band in SDR-08, and pulmonary branches in CT.}
    \label{fig:gpt_vltf_three_scenes}
\end{figure*}

\paragraph{Training Objective.}
We train the model to recover the teacher coefficients and match the decoded opacity curve according to the volume's scalar distribution.
Given teacher coefficients $C^*$, we form the clean state $x_0^*=2C^*-1$ and sample $x_t$ using \cref{eq:forward_diffusion}.
The coefficient loss is the mean squared error $X=\|\hat x_0-x_0^*\|_2^2/K$.

For curve supervision, we map $\hat x_0$ to $\hat C=\operatorname{clip}((\hat x_0+1)/2,0,1)$ and decode both $\hat C$ and $C^*$ using \cref{eq:tf_decoder}.
At $S$ uniform scalar samples $s_i=i/(S-1)$, $i=0,\ldots,S-1$, let $\hat\alpha_i$ and $\alpha_i^*$ denote the predicted and teacher opacities.
We define their absolute error $e_i=|\hat\alpha_i-\alpha_i^*|$ and the corresponding normalized histogram mass $h_i$, with $\sum_i h_i=1$.
For the teacher-nontransparent set $\mathcal I_+=\{i:\alpha_i^*>10^{-4}\}$, the curve errors are
\begingroup
\setlength{\abovedisplayskip}{5pt}
\setlength{\belowdisplayskip}{5pt}
\setlength{\abovedisplayshortskip}{3pt}
\setlength{\belowdisplayshortskip}{5pt}
\begin{equation}
    H=\sum_i h_i e_i,\qquad
    F=\frac{\sum_{i\in\mathcal I_+}h_i e_i}
             {\max(\sum_{i\in\mathcal I_+}h_i,\varepsilon_{\mathrm{num}})}.
    \label{eq:curve_error_terms}
\end{equation}
$H$ measures overall curve error weighted by voxel frequency; $F$ normalizes error within the teacher-nontransparent set so that a small voxel fraction does not dilute its contribution.
The constant $\varepsilon_{\mathrm{num}}>0$ prevents division by zero.
\endgroup
We weight the curve errors equally, $\mathcal L_{\mathrm{curve}}=(H+F)/2$, and minimize
\begin{equation}
    \mathcal L
    =\mathbb E\!\left[
        X
        +\lambda_{\mathrm c}\mathcal L_{\mathrm{curve}}
      \right].
    \label{eq:training_objective}
\end{equation}

\setcounter{topnumber}{1}
\section{Experiments}
\label{sec:experiments}

\suppressfloats[t]
\begin{table}[t]
    \centering
    \caption{\textbf{Online computational cost of transfer function design.}
    Mean per-task latency and token usage across the medical and scientific test sets.}
    \label{tab:inference_cost}
    \footnotesize
    \setlength{\tabcolsep}{2.5pt}
    \begin{tabular*}{\columnwidth}{@{\extracolsep{\fill}}llccc@{}}
        \toprule
        Method & Setting & \shortstack{LLM call\\budget}
          & \shortstack{Time/task\\(s) $\downarrow$}
          & \shortstack{Tokens/task\\(k) $\downarrow$} \\
        \midrule
        GPT-6 Astra   & Direct & 1 & 43.235 & 17.567 \\
        GPT-6.1 Sol   & Direct & 1 & 37.844 & 17.824 \\
        GPT-6.1 Terra & Direct & 1 & 18.455 & 17.266 \\
        \midrule
        GPT-6 Astra   & Few-shot & 1 & 38.920 & 30.267 \\
        GPT-6.1 Sol   & Few-shot & 1 & 47.342 & 30.499 \\
        GPT-6.1 Terra & Few-shot & 1 & 28.398 & 30.041 \\
        \midrule
        GPT-6 Astra   & Agent & $\leq 4$ & 143.514 & 118.502 \\
        GPT-6.1 Sol   & Agent & $\leq 4$ & 125.904 & 118.205 \\
        GPT-6.1 Terra & Agent & $\leq 4$ & 89.998 & 111.511 \\
        \midrule
        \textbf{VLTF (Ours)} & \shortstack[l]{Conditional\\generation}
          & 0 & \textbf{0.453} & --- \\
        \bottomrule
    \end{tabular*}
\end{table}

\textbf{Datasets.}
Our medical and scientific datasets comprise $(V,L,C^*)$ triplets of
normalized volumes, observation intents, and fixed teacher TFs from
our agentic pipeline (\cref{sec:agentic_teachers}).
We center each input domain at the origin and scale all three coordinate
axes by the same factor so that the longest extent is one, preserving
the domain's aspect ratio.
When needed, we resample onto a grid with isotropic spacing using
linear interpolation and Gaussian prefiltering for downsampling.
We then independently normalize the scalar values of each resampled
field $\bar V$ as $V(\mathbf x)=(\bar V(\mathbf x)-a)/(b-a)$,
where $a=\min_{\mathbf x}\bar V(\mathbf x)$ and
$b=\max_{\mathbf x}\bar V(\mathbf x)$.
All intents for a volume share this frozen preprocessing; TF search,
formal rendering, and training use the same normalized field, with
teacher TFs defined over $[0,1]$.
We split each dataset into training and test sets at the volume level,
keeping all intents associated with the same volume in the same split.

\emph{(1) Medical volumes.}
We constructed 7,284 volume--intent--TF triplets from all 1,228 CT scans
in TotalSegmentator v2.0.1~\cite{wasserthal2023totalsegmentator,wasserthal2023full},
with 5,825 training and 1,459 test triplets.
Intents cover anatomical morphology, spatial relationships, and material
appearance.

\emph{(2) Scientific volumes.}
We collected 752 scalar volumes from The Well, yt sample data,
JHTDB~\cite{thewellData,ytSampleData,jhtdbData}, and Open SciVis.
The PDE simulations cover fluid flow, magnetohydrodynamics, and
reaction--diffusion with varying initial conditions and physical parameters.
Scalar fields such as density, pressure, and temperature are sampled as
XYZ volumes or XYT stacks.
For each accepted, content-supported volume--intent pair, the agent
designed one teacher TF, yielding 4,460 triplets
(3,568 training and 892 test).

\textbf{Implementation details.}
Offline data construction uses GPT-6.1 Sol with \emph{high} reasoning effort.
ParaView~\cite{ParaViewColorMapping} renders at $192\!\times\!192$ during
TF search and $384\!\times\!384$ for final evaluation.
We predict opacity with fixed color maps: constant gray for medical volumes
and batlow~\cite{Crameri2023ColourMaps} for scientific volumes.
For VLTF, each opacity TF is represented by 32 coefficients of a
fixed cubic B-spline basis. The volume encoder is a MONAI
3D ResNet18~\cite{He2016ResNet} with one scalar input channel and
eight-group GroupNorm; adaptive pooling produces $4^3=64$ spatial tokens.
A frozen multilingual E5-small encoder~\cite{Wang2024MultilingualE5} uses
the \emph{query:} prefix and maximum sequence length 256, and its
384-dimensional outputs are projected to width 128.
We use $J=64$ bins for global histogram tokens and $Q=1024$ bins for
coefficient-aligned histogram statistics. We concatenate the
spatial, histogram, and intent tokens, and fuse them
with a two-layer Transformer encoder. The denoiser uses four
PixArt blocks~\cite{Chen2023PixArt} with width 128, four attention
heads, FFN width 512, zero dropout, coefficient self-attention, cross-attention to
the fused memory, and AdaLayerNormSingle timestep modulation.
We evaluate curve losses at $S=1024$ uniform scalar samples and set
the curve-loss weight $\lambda_{\mathrm c}=0.1$.
Training on three NVIDIA A100 GPUs takes approximately 9 days for the medical model and 4 days for the scientific model.

\textbf{Baselines.}
We compare with GPT-6 Astra, GPT-6.1 Sol, and GPT-6.1 Terra, all using
\emph{high} reasoning effort, under three strategies:
\emph{Direct}, one call without examples;
\emph{Few-shot}, one call with four fixed training volume--intent--TF examples; and
\emph{Agent}, the same four examples with rendering feedback and at most
four calls. All three models share strategy-specific prompts and tools.
Every method returns one TF. By default, VLTF uses the final EMA checkpoint and
50-step DDIM sampling~\cite{Song2021DDIM}.
The LLM baselines receive the intent, source slices, scalar histogram,
and metadata.
All outputs use the same 32-coefficient opacity representation and shared
rendering settings. The Agent baseline uses renderings from ten design
views to assess target visibility and iteratively refine the TF.
For final evaluation, each baseline TF is held fixed and rendered from
twelve views.

\begin{figure}[!b]
    \centering
    \includegraphics[width=8.3cm,height=4.3cm]{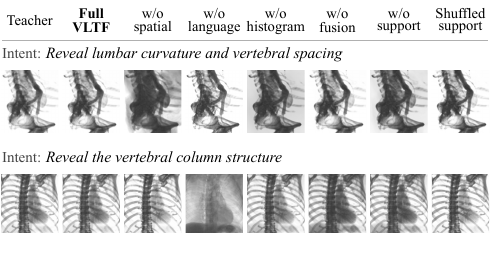}
    \caption{\textbf{Qualitative ablations on test scenes.} Teacher, Full VLTF, and six ablated variants with matched views and crops. Full VLTF reduces tissue occlusion around the target vertebral structures.}
    \label{fig:qualitative_ablation}
\end{figure}

\textbf{Comparison with LLM baselines.}
\label{sec:intent_evaluation}
\label{sec:inference_efficiency}
All quantitative evaluations and qualitative comparisons use the test sets defined above.
In \cref{fig:gpt_vltf_three_scenes}, VLTF more clearly reveals the requested
CFD features, the curved band in SDR-08, and CT branches while retaining
surrounding context.
Expert ratings match the best baseline on medical cases and exceed all
baselines on scientific cases (Supplementary Material~\ref{supp:expert_evaluation}).

\Cref{tab:inference_cost} reports mean online latency and token usage
per task across the medical and scientific test sets.
We measure online wall-clock latency from loading preprocessed
inputs until TF export or request termination.
Offline volume preprocessing, one-time initialization, and final
evaluation rendering are excluded.
VLTF takes 0.453\,s per task on a single A100, compared with
18.455--143.514\,s for the GPT baselines, and requires no online LLM calls.

\Cref{fig:medical_ct_qualitative} pairs teacher and VLTF renderings,
detail crops, and opacity TFs for medical
test scenes. \Cref{fig:scientific_multi_intent} presents qualitative
results on scientific test scenes.

\begin{table}[t]
    \centering
    \caption{\textbf{Quantitative ablation.}
    $X$ measures final coefficient-state MSE;
    $H$ and $F$ follow \cref{eq:curve_error_terms}.
    $\Delta X$, $\Delta H$, and $\Delta F$ are relative changes from Full.
    Results are averaged over the combined medical and scientific test sets.}
    \label{tab:component_ablation}
    \scriptsize
    \setlength{\tabcolsep}{1.5pt}
    \renewcommand{\arraystretch}{1.15}
    \newcommand{\ablrowlabel}[1]{\parbox[c]{0.21\columnwidth}{\raggedright #1\strut}}
    \begin{tabular*}{\columnwidth}{@{\extracolsep{\fill}}lrrrrrr@{}}
        \toprule
        Variant & $X\downarrow$ & $H\downarrow$ & $F\downarrow$
          & $\Delta X$ & $\Delta H$ & $\Delta F$ \\
        \midrule
        \textbf{Full VLTF} & \textbf{0.059786} & \textbf{0.005157} & \textbf{0.025191}
          & --- & --- & --- \\
        \midrule
        \ablrowlabel{w/o spatial features} & 0.092925 & 0.005264 & 0.026232 & +55.43\% & +2.07\% & +4.13\% \\
        \ablrowlabel{w/o language} & 0.244576 & 0.011080 & 0.044484 & +309.09\% & +114.85\% & +76.59\% \\
        \ablrowlabel{w/o global histogram information} & 0.105525 & 0.005520 & 0.029447 & +76.50\% & +7.04\% & +16.89\% \\
        \ablrowlabel{w/o fusion encoder} & 0.062568 & 0.005744 & 0.026602 & +4.65\% & +11.38\% & +5.60\% \\
        \midrule
        \ablrowlabel{w/o support features} & 0.077792 & 0.005922 & 0.030040 & +30.12\% & +14.83\% & +19.25\% \\
        \ablrowlabel{Shuffled support features} & 0.073023 & 0.007500 & 0.036623 & +22.14\% & +45.43\% & +45.38\% \\
        \bottomrule
    \end{tabular*}
\end{table}

\textbf{Ablation Studies.}
\Cref{tab:component_ablation} compares seven variants,
each retrained using Full's training settings and evaluated
with the same sampling budget.
\emph{Full} uses all conditioning paths.
\emph{w/o spatial features} zeros the 3D-backbone features.
\emph{w/o language} uses a fixed null intent.
\emph{w/o global histogram information} constructs $Z_H$ from a uniform
histogram, retaining $A_k(V)$.
\emph{w/o fusion encoder} replaces the fusion Transformer with token-wise
LayerNorm, retaining all modalities.
\emph{w/o support features} sets $A_k(V)=0$, while
\emph{Shuffled support features} replaces $A_k(V)$ with $A_{\pi(k)}(V)$
during training and inference, using a non-identity permutation $\pi$.
Both retain $P_k$ and $Z_H$.
Full has the lowest $X$, $H$, and $F$; removing language raises $H$ most (+114.85\%).
Shuffling raises $H$ more than removing support features
(+45.43\% versus +14.83\%), supporting the benefit of correct support--coefficient alignment.
Full reduces occlusion (\cref{fig:qualitative_ablation}).
See Supplementary Material~\ref{supp:conditioning_ablation_protocol} for detailed ablation settings.
Supplementary Material~\ref{supp:regression_ablation} reports the direct MLP/Transformer comparison.

\section{Conclusion}
\label{sec:conclusion}

We introduced VLTF, a framework that learns to generate transfer functions from volumes and natural-language intents using offline agentic supervision.
VLTFDataset captures iterative TF design as training triplets, while Histogram--Coefficient Alignment guides conditional diffusion over compact B-spline coefficients.
Experiments on medical and scientific volumes demonstrate high-quality, intent-dependent visualizations with a mean generation time of 0.453\,s on a single A100, without online agentic search.

\clearpage
\section*{LLM Usage Statement}
OpenAI Codex assisted with organizing the manuscript, editing language, checking correspondence between the description and the implementation, and preparing LaTeX sources. The authors are responsible for validating the method, experiments, citations, and final claims.

{
    \linespread{0.98}\small
    \setlength{\bibsep}{0.5pt plus 0.25pt}
    \bibliographystyle{ieeenat_fullname}
    \bibliography{main}

\begin{thebibliography}{56}
\providecommand{\natexlab}[1]{#1}
\providecommand{\url}[1]{\texttt{#1}}
\expandafter\ifx\csname urlstyle\endcsname\relax
  \providecommand{\doi}[1]{doi: #1}\else
  \providecommand{\doi}{doi: \begingroup \urlstyle{rm}\Url}\fi

\bibitem[Agus et~al.(2022)Agus, Aboulhassan, Al-Thelaya, Pintore, Gobbetti,
  Cal{\`i}, and Schneider]{Agus2022VolumePuzzle}
Marco Agus, Amal Aboulhassan, Khaled Al-Thelaya, Giovanni Pintore, Enrico
  Gobbetti, Corrado Cal{\`i}, and Jens Schneider.
\newblock Volume puzzle: visual analysis of segmented volume data with
  multivariate attributes.
\newblock In \emph{2022 IEEE Visualization and Visual Analytics (VIS)}, pages
  130--134, 2022.

\bibitem[Ai et~al.(2026{\natexlab{a}})Ai, Do, and Wang]{Ai2026HiLSVA}
Kuangshi Ai, Patrick~Phuoc Do, and Chaoli Wang.
\newblock {HiLSVA}: Design and evaluation of a human-in-the-loop agentic system
  for scientific visualization.
\newblock arXiv:2606.26614, 2026{\natexlab{a}}.

\bibitem[Ai et~al.(2026{\natexlab{b}})Ai, Tang, and Wang]{Ai2026NLI4VolVis}
Kuangshi Ai, Kaiyuan Tang, and Chaoli Wang.
\newblock {NLI4VolVis}: Natural language interaction for volume visualization
  via {LLM} multi-agents and editable {3D} {Gaussian} splatting.
\newblock \emph{IEEE Transactions on Visualization and Computer Graphics},
  32\penalty0 (1):\penalty0 46--56, 2026{\natexlab{b}}.

\bibitem[Ballantyne et~al.(2026)Ballantyne, Shrestha, Grosset, Gilray, and
  Bujack]{Ballantyne2026SIVA}
Michael Ballantyne, Aayush~Kaji Shrestha, Pascal Grosset, Thomas Gilray, and
  Roxana Bujack.
\newblock {SIVA}: A conversational and declarative scientific visualization
  tool.
\newblock In \emph{IEEE Visualization and Visual Analytics (VIS)}, 2026.
\newblock Accepted short paper.

\bibitem[Biswas et~al.(2026)Biswas, Turton, Ranasinghe, Jones, Love, Jones,
  Hagberg, Shen, DeBardeleben, and Lawrence]{Biswas2026VizGenie}
Ayan Biswas, Terece~L. Turton, Nishath~Rajiv Ranasinghe, Shawn Jones, Bradley
  Love, William Jones, Aric Hagberg, Han-Wei Shen, Nathan DeBardeleben, and
  Earl Lawrence.
\newblock {VizGenie}: Toward self-refining, domain-aware workflows for
  next-generation scientific visualization.
\newblock \emph{IEEE Transactions on Visualization and Computer Graphics},
  32\penalty0 (1):\penalty0 1021--1031, 2026.

\bibitem[Boorboor et~al.(2024)Boorboor, Castellana, Kim, Chen, Beyer, Pfister,
  and Kaufman]{Boorboor2024VoxAR}
Saeed Boorboor, Matthew~S. Castellana, Yoonsang Kim, Zhutian Chen, Johanna
  Beyer, Hanspeter Pfister, and Arie~E. Kaufman.
\newblock {VoxAR}: Adaptive visualization of volume rendered objects in optical
  see-through augmented reality.
\newblock \emph{IEEE Transactions on Visualization and Computer Graphics},
  30\penalty0 (10):\penalty0 6801--6812, 2024.

\bibitem[Chen et~al.(2023)Chen, Yu, Ge, Yao, Xie, Wu, Wang, Kwok, Luo, Lu, and
  Li]{Chen2023PixArt}
Junsong Chen, Jincheng Yu, Chongjian Ge, Lewei Yao, Enze Xie, Yue Wu, Zhongdao
  Wang, James Kwok, Ping Luo, Huchuan Lu, and Zhenguo Li.
\newblock {PixArt-$\alpha$}: Fast training of diffusion transformer for
  photorealistic text-to-image synthesis.
\newblock arXiv:2310.00426, 2023.

\bibitem[Correa and Ma(2009)]{Correa2009Visibility}
Carlos~D. Correa and Kwan-Liu Ma.
\newblock Visibility-driven transfer functions.
\newblock In \emph{IEEE Pacific Visualization Symposium}, pages 177--184, 2009.

\bibitem[Crameri(2023)]{Crameri2023ColourMaps}
Fabio Crameri.
\newblock Scientific colour maps, 2023.

\bibitem[de~Boor(2001)]{deBoor2001Splines}
Carl de Boor.
\newblock \emph{A Practical Guide to Splines}.
\newblock Springer-Verlag, revised edition, 2001.

\bibitem[Dyken et~al.(2026)Dyken, Sewell, Usher, DeBardeleben, Petruzza, and
  Kumar]{Dyken2026VEG}
Landon Dyken, Andres Sewell, Will Usher, Nathan DeBardeleben, Steve Petruzza,
  and Sidharth Kumar.
\newblock Volume encoding {Gaussians}: Transfer function-agnostic {3D}
  {Gaussians} for volume rendering.
\newblock \emph{IEEE Transactions on Visualization and Computer Graphics},
  32\penalty0 (6):\penalty0 4883--4893, 2026.

\bibitem[Engel et~al.(2025)Engel, Sick, and Ropinski]{Engel2025SegmentationTF}
Dominik Engel, Leon Sick, and Timo Ropinski.
\newblock Leveraging self-supervised vision transformers for segmentation-based
  transfer function design.
\newblock \emph{IEEE Transactions on Visualization and Computer Graphics},
  31\penalty0 (8):\penalty0 4357--4368, 2025.

\bibitem[Gao et~al.(2026)Gao, Planche, Zheng, Choudhuri, Nguyen, Chen, and
  Wu]{Gao2026RenderFM}
Zhongpai Gao, Benjamin Planche, Meng Zheng, Anwesa Choudhuri, Van~Nguyen
  Nguyen, Terrence Chen, and Ziyan Wu.
\newblock {Render-FM}: Feedforward model for real-time photorealistic
  volumetric rendering.
\newblock In \emph{European Conference on Computer Vision}, 2026.
\newblock Accepted paper.

\bibitem[Haidacher et~al.(2010)Haidacher, Patel, Bruckner, Kanitsar, and
  Gr{\"o}ller]{Haidacher2010Statistical}
Martin Haidacher, Daniel Patel, Stefan Bruckner, Armin Kanitsar, and Eduard
  Gr{\"o}ller.
\newblock Volume visualization based on statistical transfer-function spaces.
\newblock In \emph{IEEE Pacific Visualization Symposium}, pages 17--24, 2010.

\bibitem[He et~al.(2016)He, Zhang, Ren, and Sun]{He2016ResNet}
Kaiming He, Xiangyu Zhang, Shaoqing Ren, and Jian Sun.
\newblock Deep residual learning for image recognition.
\newblock In \emph{IEEE Conference on Computer Vision and Pattern Recognition},
  2016.

\bibitem[He et~al.(2023)He, Tao, Yang, Dai, and Lin]{He2023Voxel2vec}
Xiangyang He, Yubo Tao, Shuoliu Yang, Haoran Dai, and Hai Lin.
\newblock {voxel2vec}: A natural language processing approach to learning
  distributed representations for scientific data.
\newblock \emph{IEEE Transactions on Visualization and Computer Graphics},
  29\penalty0 (10):\penalty0 4296--4311, 2023.

\bibitem[Himmler and G{\"u}nther(2024)]{Himmler2024Transmittance}
Paul Himmler and Tobias G{\"u}nther.
\newblock Transmittance-based extinction and viewpoint optimization.
\newblock \emph{Computer Graphics Forum}, 43\penalty0 (3):\penalty0 e15096,
  2024.

\bibitem[Ho et~al.(2020)Ho, Jain, and Abbeel]{Ho2020DDPM}
Jonathan Ho, Ajay Jain, and Pieter Abbeel.
\newblock Denoising diffusion probabilistic models.
\newblock In \emph{Advances in Neural Information Processing Systems}, 2020.

\bibitem[Hou et~al.(2025)Hou, Zhang, Xiong, Duan, Pu, Tong, Zhao, Zhu, Qiao,
  Dai, and Chen]{Hou2025Dita}
Zhi Hou, Tianyi Zhang, Yuwen Xiong, Haonan Duan, Hengjun Pu, Ronglei Tong,
  Chengyang Zhao, Xizhou Zhu, Yu Qiao, Jifeng Dai, and Yuntao Chen.
\newblock {Dita}: Scaling diffusion transformer for generalist
  vision-language-action policy.
\newblock In \emph{Proceedings of the IEEE/CVF International Conference on
  Computer Vision (ICCV)}, 2025.

\bibitem[Huang et~al.(2025)Huang, Miao, Kim, Townsend, Champley, Tringe,
  Pascucci, and Bremer]{Huang2025Bimodal}
Xuan Huang, Haichao Miao, Hyojin Kim, Andrew Townsend, Kyle Champley, Joseph
  Tringe, Valerio Pascucci, and Peer-Timo Bremer.
\newblock Bimodal visualization of industrial {X-Ray} and neutron computed
  tomography data.
\newblock \emph{IEEE Transactions on Visualization and Computer Graphics},
  31\penalty0 (4):\penalty0 2196--2210, 2025.

\bibitem[Jadhav et~al.(2023)Jadhav, Torkaman, Tannenbaum, Nadeem, and
  Kaufman]{Jadhav2023Bhattacharyya}
Shreeraj Jadhav, Mahsa Torkaman, Allen Tannenbaum, Saad Nadeem, and Arie~E.
  Kaufman.
\newblock Volume exploration using multidimensional {Bhattacharyya} flow.
\newblock \emph{IEEE Transactions on Visualization and Computer Graphics},
  29\penalty0 (3):\penalty0 1651--1663, 2023.

\bibitem[Jeon et~al.(2026)Jeon, Tang, Wang, and Jeong]{Jeon2026SuperGaussian}
Suemin Jeon, Kaiyuan Tang, Chaoli Wang, and Won-Ki Jeong.
\newblock {Super-Gaussian}: Interactive scene editing for {3D} {Gaussian}
  splatting and {NLI}-based volume visualization in virtual reality.
\newblock In \emph{IEEE Visualization and Visual Analytics (VIS)}, 2026.
\newblock Accepted paper.

\bibitem[Jeong and Jeong(2026)]{Jeong2026SemanticDecomposition}
Haejin Jeong and Won-Ki Jeong.
\newblock Automatic transfer function design via {MLLM}-assisted {2D} semantic
  decomposition.
\newblock In \emph{IEEE Visualization and Visual Analytics (VIS)}, 2026.
\newblock Accepted paper.

\bibitem[Jeong et~al.(2024)Jeong, Li, Johnson, Liu, and Berger]{Jeong2024T2TF}
Sangwon Jeong, Jixian Li, Christopher Johnson, Shusen Liu, and Matthew Berger.
\newblock Text-based transfer function design for semantic volume rendering.
\newblock arXiv:2406.15634, 2024.

\bibitem[{Johns Hopkins Turbulence Database}(n.d.)]{jhtdbData}
{Johns Hopkins Turbulence Database}.
\newblock {JHTDB} data portal.
\newblock \url{https://turbulence.idies.jhu.edu/home}, n.d.
\newblock Official database portal. Accessed October 28, 2026.

\bibitem[Kindlmann and Durkin(1998)]{Kindlmann1998SemiAutomatic}
Gordon Kindlmann and James~W. Durkin.
\newblock Semi-automatic generation of transfer functions for direct volume
  rendering.
\newblock In \emph{IEEE Symposium on Volume Visualization}, pages 79--86, 1998.

\bibitem[Kniss et~al.(2002)Kniss, Kindlmann, and
  Hansen]{Kniss2002Multidimensional}
Joe Kniss, Gordon Kindlmann, and Charles Hansen.
\newblock Multidimensional transfer functions for interactive volume rendering.
\newblock \emph{IEEE Transactions on Visualization and Computer Graphics},
  8\penalty0 (3):\penalty0 270--285, 2002.

\bibitem[Kumar et~al.(2024)Kumar, Zhang, Xin, Yan, Huang, Xu, and
  Mueller]{Kumar2024RadVolViz}
Ayush Kumar, Xinyu Zhang, Huolin~L. Xin, Hanfei Yan, Xiaojing Huang, Wei Xu,
  and Klaus Mueller.
\newblock {RadVolViz}: An information display-inspired transfer function editor
  for multivariate volume visualization.
\newblock \emph{IEEE Transactions on Visualization and Computer Graphics},
  30\penalty0 (8):\penalty0 4464--4479, 2024.

\bibitem[Lei et~al.(2025)Lei, Jankowai, Hristov, Carr, Denby, Masood, and
  Hotz]{Lei2025TraitDesign}
Danhua Lei, Jochen Jankowai, Petar Hristov, Hamish Carr, Leif Denby, Talha~Bin
  Masood, and Ingrid Hotz.
\newblock Multi-field visualization: Trait design and trait-induced merge
  trees.
\newblock \emph{IEEE Transactions on Visualization and Computer Graphics},
  31\penalty0 (10):\penalty0 6677--6690, 2025.

\bibitem[Levoy(1988)]{Levoy1988Display}
Marc Levoy.
\newblock Display of surfaces from volume data.
\newblock \emph{IEEE Computer Graphics and Applications}, 8\penalty0
  (3):\penalty0 29--37, 1988.

\bibitem[Liu et~al.(2024)Liu, Miao, Li, Olson, Pascucci, and
  Bremer]{Liu2024AVA}
Shusen Liu, Haichao Miao, Zhimin Li, Matthew Olson, Valerio Pascucci, and
  Peer-Timo Bremer.
\newblock {AVA}: Towards autonomous visualization agents through visual
  perception-driven decision-making.
\newblock \emph{Computer Graphics Forum}, 43\penalty0 (3):\penalty0 e15093,
  2024.

\bibitem[Liu et~al.(2025)Liu, Miao, and Bremer]{Liu2025ParaViewMCP}
Shusen Liu, Haichao Miao, and Peer-Timo Bremer.
\newblock {ParaView-MCP}: An autonomous visualization agent with direct tool
  use.
\newblock arXiv:2505.07064, 2025.

\bibitem[Ljung et~al.(2016)Ljung, Kr{\"u}ger, Gr{\"o}ller, Hadwiger, Hansen,
  and Ynnerman]{Ljung2016Survey}
Patric Ljung, Jens Kr{\"u}ger, Eduard Gr{\"o}ller, Markus Hadwiger, Charles~D.
  Hansen, and Anders Ynnerman.
\newblock State of the art in transfer functions for direct volume rendering.
\newblock \emph{Computer Graphics Forum}, 35\penalty0 (3):\penalty0 669--691,
  2016.

\bibitem[Loshchilov and Hutter(2019)]{Loshchilov2019AdamW}
Ilya Loshchilov and Frank Hutter.
\newblock Decoupled weight decay regularization.
\newblock In \emph{International Conference on Learning Representations}, 2019.

\bibitem[Max(1995)]{Max1995Optical}
Nelson Max.
\newblock Optical models for direct volume rendering.
\newblock \emph{IEEE Transactions on Visualization and Computer Graphics},
  1\penalty0 (2):\penalty0 99--108, 1995.

\bibitem[Nguyen et~al.(2023)Nguyen, Bohak, Engel, Mindek, Strnad, Wonka, Li,
  Ropinski, and Viola]{Nguyen2023NanoOtzi}
Ngan Nguyen, Ciril Bohak, Dominik Engel, Peter Mindek, Ond{\v r}ej Strnad,
  Peter Wonka, Sai Li, Timo Ropinski, and Ivan Viola.
\newblock Finding {Nano-{\"O}tzi}: Cryo-electron tomography visualization
  guided by learned segmentation.
\newblock \emph{IEEE Transactions on Visualization and Computer Graphics},
  29\penalty0 (10):\penalty0 4198--4214, 2023.

\bibitem[Nichol and Dhariwal(2021)]{Nichol2021ImprovedDDPM}
Alexander~Quinn Nichol and Prafulla Dhariwal.
\newblock Improved denoising diffusion probabilistic models.
\newblock In \emph{Proceedings of the 38th International Conference on Machine
  Learning}, pages 8162--8171, 2021.

\bibitem[Pan et~al.(2024)Pan, Lu, Li, Chen, Wang, Zhu, Yu, and
  Chen]{Pan2024DesignGalleries}
Bo Pan, Jiaying Lu, Haoxuan Li, Weifeng Chen, Yiyao Wang, Minfeng Zhu, Chenhao
  Yu, and Wei Chen.
\newblock Differentiable design galleries: A differentiable approach to explore
  the design space of transfer functions.
\newblock \emph{IEEE Transactions on Visualization and Computer Graphics},
  30\penalty0 (1):\penalty0 1369--1379, 2024.

\bibitem[{ParaView Developers}(n.d.)]{ParaViewColorMapping}
{ParaView Developers}.
\newblock {ParaView} reference manual: Color maps and transfer functions.
\newblock
  \url{https://docs.paraview.org/en/latest/ReferenceManual/colorMapping.html},
  n.d.
\newblock Accessed October 22, 2026.

\bibitem[Peebles and Xie(2023)]{Peebles2023DiT}
William Peebles and Saining Xie.
\newblock Scalable diffusion models with transformers.
\newblock In \emph{Proceedings of the IEEE/CVF International Conference on
  Computer Vision}, pages 4195--4205, 2023.

\bibitem[Song et~al.(2021)Song, Meng, and Ermon]{Song2021DDIM}
Jiaming Song, Chenlin Meng, and Stefano Ermon.
\newblock Denoising diffusion implicit models.
\newblock In \emph{International Conference on Learning Representations}, 2021.

\bibitem[Takahashi et~al.(2004)Takahashi, Takeshima, and
  Fujishiro]{Takahashi2004Skeleton}
Shigeo Takahashi, Yuriko Takeshima, and Issei Fujishiro.
\newblock Topological volume skeletonization and its application to transfer
  function design.
\newblock \emph{Graphical Models}, 66\penalty0 (1):\penalty0 24--49, 2004.

\bibitem[Tang and Wang(2025)]{Tang2025StyleRF}
Kaiyuan Tang and Chaoli Wang.
\newblock {StyleRF-VolVis}: Style transfer of neural radiance fields for
  expressive volume visualization.
\newblock \emph{IEEE Transactions on Visualization and Computer Graphics},
  31\penalty0 (1):\penalty0 613--623, 2025.

\bibitem[Tang et~al.(2025)Tang, Yao, and Wang]{Tang2025IVRGS}
Kaiyuan Tang, Siyuan Yao, and Chaoli Wang.
\newblock {iVR-GS}: Inverse volume rendering for explorable visualization via
  editable {3D} {Gaussian} splatting.
\newblock \emph{IEEE Transactions on Visualization and Computer Graphics},
  31\penalty0 (6):\penalty0 3783--3795, 2025.

\bibitem[The Well()]{thewellData}
The Well.
\newblock {The Well}: Physics simulation datasets.
\newblock \url{https://polymathic-ai.org/the_well/}, n.d.
\newblock Official dataset documentation. Accessed October 28, 2026.

\bibitem[{The yt Project}(n.d.)]{ytSampleData}
{The yt Project}.
\newblock Sample data.
\newblock \url{https://yt-project.org/data/}, n.d.
\newblock Official sample-data catalogue. Accessed October 28, 2026.

\bibitem[Viola et~al.(2004)Viola, Kanitsar, and
  Gr{\"o}ller]{Viola2004Importance}
Ivan Viola, Armin Kanitsar, and Eduard Gr{\"o}ller.
\newblock Importance-driven volume rendering.
\newblock In \emph{IEEE Visualization}, pages 139--145, 2004.

\bibitem[Wang(2020)]{Wang2020Isovalue}
Cuilan Wang.
\newblock Representative isovalue detection and isosurface segmentation using
  novel isosurface measures.
\newblock \emph{Computer Graphics Forum}, 39\penalty0 (3):\penalty0 37--47,
  2020.

\bibitem[Wang et~al.(2024)Wang, Yang, Huang, Yang, Majumder, and
  Wei]{Wang2024MultilingualE5}
Liang Wang, Nan Yang, Xiaolong Huang, Linjun Yang, Rangan Majumder, and Furu
  Wei.
\newblock Multilingual {E5} text embeddings: A technical report.
\newblock arXiv:2402.05672, 2024.

\bibitem[Wang et~al.(2025)Wang, Pan, Wang, Liu, Mao, Liu, Zhu, Huang, Chen,
  Zhang, and Chen]{Wang2025IntuiTF}
Yiyao Wang, Bo Pan, Ke Wang, Han Liu, Jinyuan Mao, Yuxin Liu, Minfeng Zhu,
  Xiuqi Huang, Weifeng Chen, Bo Zhang, and Wei Chen.
\newblock {IntuiTF}: {MLLM}-guided transfer function optimization for direct
  volume rendering.
\newblock arXiv:2506.18407, 2025.

\bibitem[Wasserthal(2023)]{wasserthal2023full}
Jakob Wasserthal.
\newblock Dataset with segmentations of 117 important anatomical structures in
  1228 {CT} images, 2023.

\bibitem[Wasserthal et~al.(2023)Wasserthal, Breit, Meyer, Pradella, Hinck,
  Sauter, Heye, Boll, Cyriac, Yang, Bach, and
  Segeroth]{wasserthal2023totalsegmentator}
Jakob Wasserthal, Hanns-Christian Breit, Manfred~T. Meyer, Maurice Pradella,
  Daniel Hinck, Alexander~W. Sauter, Tobias Heye, Daniel~T. Boll, Joshy Cyriac,
  Shan Yang, Michael Bach, and Martin Segeroth.
\newblock {TotalSegmentator}: Robust segmentation of 104 anatomic structures in
  {CT} images.
\newblock \emph{Radiology: Artificial Intelligence}, 5\penalty0 (5):\penalty0
  e230024, 2023.

\bibitem[Weber et~al.(2007)Weber, Dillard, Carr, Pascucci, and
  Hamann]{Weber2007Topology}
Gunther~H. Weber, Scott~E. Dillard, Hamish Carr, Valerio Pascucci, and Bernd
  Hamann.
\newblock Topology-controlled volume rendering.
\newblock \emph{IEEE Transactions on Visualization and Computer Graphics},
  13\penalty0 (2):\penalty0 330--341, 2007.

\bibitem[Weiss and Navab(2021)]{Weiss2021DeepDVR}
Jakob Weiss and Nassir Navab.
\newblock Deep direct volume rendering: Learning visual feature mappings from
  exemplary images.
\newblock arXiv:2106.05429, 2021.

\bibitem[Weiss and Westermann(2022)]{Weiss2022DiffDVR}
Sebastian Weiss and R{\"u}diger Westermann.
\newblock Differentiable direct volume rendering.
\newblock \emph{IEEE Transactions on Visualization and Computer Graphics},
  28\penalty0 (1):\penalty0 562--572, 2022.

\bibitem[Yoo et~al.(2025)Yoo, Kim, and Jang]{Yoo2025TwoLevel}
Sangbong Yoo, Seokyeon Kim, and Yun Jang.
\newblock Two-level transfer functions using {t-SNE} for data segmentation in
  direct volume rendering.
\newblock \emph{IEEE Transactions on Visualization and Computer Graphics},
  31\penalty0 (9):\penalty0 5948--5961, 2025.

\end{thebibliography}
}

\clearpage
\setcounter{section}{0}
\renewcommand{\thesection}{\Alph{section}}
\renewcommand{\theHsection}{supp.\Alph{section}}

\twocolumn[{
\begin{minipage}{\textwidth}
    {\centering\Large
    \textbf{\thetitle}\\
    \vspace{0.5em}Supplementary Material\\
    \vspace{1.0em}\par}
    \section{Human Expert Assessment}
    \label{supp:expert_evaluation}
    \begin{center}
    \centering
    \captionsetup{hypcap=false}
    \captionof{table}{\textbf{Human expert assessment of medical and scientific volumes.}
    IA: intent alignment; TV: target visibility; CP: context preservation.
    Human experts scored 216 test volume--intent pairs (108 per domain) on a scale from 1 to 5 ($\uparrow$).
    For each domain, scores are averaged over the six experts and evaluated pairs, then rounded to one decimal place.
    Best and second-best scores are shown in bold and italics, respectively;
    ties receive the same formatting.}
    \label{tab:expert_evaluation}
    \small
    \setlength{\tabcolsep}{5pt}
    \newcommand{\expertBest}[1]{\textbf{#1}}
    \newcommand{\expertSecond}[1]{\textit{#1}}
    \begin{tabular*}{\textwidth}{@{\extracolsep{\fill}}llcccccc@{}}
        \toprule
        & & \multicolumn{3}{c}{Medical volumes}
          & \multicolumn{3}{c}{Scientific volumes} \\
        \cmidrule(lr){3-5}\cmidrule(lr){6-8}
        Method & Setting & IA & TV & CP & IA & TV & CP \\
        \midrule
        GPT-6 Astra   & Direct   & 1.0 & 1.0 & 2.0 & 2.0 & 2.0 & 2.5 \\
        GPT-6.1 Sol   & Direct   & 1.0 & 1.0 & 2.0 & 2.0 & 2.0 & 2.5 \\
        GPT-6.1 Terra & Direct   & 1.0 & 1.0 & 2.0 & 1.5 & 1.5 & 2.5 \\
        \midrule
        GPT-6 Astra   & Few-shot & 1.0 & 1.0 & 2.0 & 1.5 & 1.5 & 2.5 \\
        GPT-6.1 Sol   & Few-shot & 1.0 & 1.0 & 2.0 & 1.5 & 1.5 & 2.5 \\
        GPT-6.1 Terra & Few-shot & 1.0 & 1.0 & 2.0 & 1.5 & 1.5 & 2.5 \\
        \midrule
        GPT-6 Astra   & Agent    & \expertBest{4.0} & \expertBest{4.0} & \expertBest{4.0} & 2.0 & 2.0 & 2.5 \\
        GPT-6.1 Sol   & Agent    & 1.0 & 1.0 & 2.0 & \expertSecond{2.5} & \expertSecond{2.5} & \expertSecond{3.0} \\
        GPT-6.1 Terra & Agent    & \expertSecond{2.0} & \expertSecond{2.0} & \expertSecond{3.0} & 1.5 & 1.5 & 2.0 \\
        \midrule
        \textbf{VLTF (Ours)} & Conditional generation
          & \expertBest{4.0} & \expertBest{4.0} & \expertBest{4.0}
          & \expertBest{3.5} & \expertBest{3.5} & \expertBest{3.5} \\
        \bottomrule
    \end{tabular*}
    \captionsetup{hypcap=true}
\end{center}

\end{minipage}
\vspace{1em}
}]

\paragraph{Scope and scoring.}
\Cref{tab:expert_evaluation} reports human expert ratings for 216 test
volume--intent pairs, with 108 pairs in each of the medical and scientific
domains. Each domain includes 36 test volumes with three observation
intents per volume. Volumes and intents were selected to cover diverse
volumetric data and structural targets.
All methods were evaluated on the same volume--intent pairs using
identical views for each pair.
Six experts in scientific domains and six medical experts participated.
Each pair was scored by all six experts in its domain, who assessed the
observation intent and corresponding renderings using three criteria on a
five-point scale, where higher is better:
\begin{itemize}
    \item \textbf{Intent alignment (IA):} how fully the visualization
    expresses the requested observation goal.
    \item \textbf{Target visibility (TV):} how clearly the target
    structures can be discerned despite surrounding occlusion.
    \item \textbf{Context preservation (CP):} how well the visualization
    retains the surrounding structures needed to interpret the target
    and its relationships, as specified by the intent.
\end{itemize}
For each criterion, 1 means not met, 2 mostly unmet, 3 partially met,
4 mostly met, and 5 fully met.
\paragraph{Reporting.}
For each method and criterion, we report the arithmetic mean over all
six experts and all evaluated volume--intent pairs within each domain.
Medical and scientific scores are reported separately.

\paragraph{Baseline availability.}
We could not obtain an author-released implementation of
T2TF~\cite{Jeong2024T2TF} for our evaluation. The available public
IntuiTF~\cite{Wang2025IntuiTF} release provided a partial implementation
that was insufficient for reproducing its complete experimental
pipeline. We therefore did not include these methods as reproduced
baselines.

\section{TF Construction Details}
\label{supp:tf_construction}

\subsection{B-spline Specification}
\label{supp:bspline_specification}

B-splines~\cite{deBoor2001Splines} provide a locally supported basis
for representing piecewise-polynomial curves. A nondecreasing knot
vector $\boldsymbol\tau$ partitions the scalar domain into intervals,
and the degree $p$ specifies the polynomial degree on each interval.
The basis functions are defined by the Cox--de Boor recursion:
\begin{equation}
\begin{aligned}
    B_{k,0}(s)&=\begin{cases}
        1, & \tau_k\leq s<\tau_{k+1},\\
        0, & \text{otherwise},
    \end{cases}\\
    B_{k,p}(s)&=\frac{s-\tau_k}{\tau_{k+p}-\tau_k}B_{k,p-1}(s)\\
    &\quad+\frac{\tau_{k+p+1}-s}{\tau_{k+p+1}-\tau_{k+1}}
        B_{k+1,p-1}(s),\quad p\geq1.
\end{aligned}
\label{eq:supp_bspline_recursion}
\end{equation}
Terms with zero denominators are defined as zero; the right endpoint
is handled explicitly below.

We use $K=32$ cubic basis functions, $B_k=B_{k,3}$, to decode opacity
as $\alpha_C(s)=\sum_{k=0}^{31}B_k(s)C_k$
(\cref{eq:tf_decoder}). The basis is fixed, so generating a TF requires
predicting only the coefficient vector $C$.
The basis functions are nonnegative and form a partition of unity:
\begin{equation}
    B_k(s)\geq0,\qquad \sum_{k=0}^{31}B_k(s)=1,
    \quad s\in[0,1].
    \label{eq:supp_bspline_partition}
\end{equation}
Thus, $C\in[0,1]^{32}$ guarantees $\alpha_C(s)\in[0,1]$.
Each $B_k$ is supported on $[\tau_k,\tau_{k+4}]$, so changing $C_k$
affects opacity only within this interval. Overlapping supports let
neighboring coefficients jointly shape the curve and provide the local
scalar intervals used in Histogram--Coefficient Alignment.

We use an open uniform knot vector $\boldsymbol\tau$ with four repeated
knots at each boundary:
\begin{equation}
    \boldsymbol\tau=
    \left(0,0,0,0,\frac{1}{29},\ldots,\frac{28}{29},1,1,1,1\right).
    \label{eq:supp_knots}
\end{equation}
With zero-based indexing, the support endpoints and Greville point
used in Histogram--Coefficient Alignment are
\begin{equation}
    \ell_k=\tau_k,\quad r_k=\tau_{k+4},\quad
    g_k=\frac{\tau_{k+1}+\tau_{k+2}+\tau_{k+3}}{3}.
    \label{eq:supp_greville}
\end{equation}
At the right boundary we explicitly set
$B_{31}(1)=1$ and all other basis values to zero.
The clamped knots give $\alpha_C(0)=C_0$ and $\alpha_C(1)=C_{31}$;
interior knots are simple, giving $C^2$ continuity.

\subsection{Teacher TF Fitting}
\label{supp:teacher_fitting}

The search agent specifies a piecewise-linear proposal $p(s)$ through
$M$ control points $(u_m,a_m)$, with $2\leq M\leq512$,
$0=u_0<\cdots<u_{M-1}=1$, and $a_m\in[0,1]$.
The agent chooses both endpoint opacities; neither is forced to zero.
We fit the proposal on the deduplicated sample set
\begin{equation}
\begin{aligned}
\mathcal S={}&\{i/4096\}_{i=0}^{4096}\\
&{}\cup\bigcup_{m=0}^{M-2}
\left\{u_m+\frac{j}{32}(u_{m+1}-u_m)\right\}_{j=0}^{32}.
\end{aligned}
\label{eq:supp_fit_samples}
\end{equation}
The additional samples retain every proposal corner and sample narrow
intervals that the uniform grid alone could miss.
Using the basis in \cref{supp:bspline_specification}, we solve
\begin{equation}
\begin{aligned}
\min_{C\in[0,1]^{32}}\quad&
\sum_{s\in\mathcal S}\left(\sum_{k=0}^{31}B_k(s)C_k-p(s)\right)^2\\
\text{subject to}\quad&C_0=a_0,\qquad C_{31}=a_{M-1}.
\end{aligned}
\label{eq:supp_teacher_fit}
\end{equation}
We subtract the two fixed endpoint contributions and solve for the
remaining 30 coefficients with SciPy's bounded-variable least-squares
solver (BVLS), using tolerance $10^{-11}$ and at most 400 iterations.
The objective uses equal weights per sample and no smoothness penalty.
A nonconvergent fit is rejected as a numerical failure.

Fitting uses float64 arithmetic. We clip numerical roundoff to $[0,1]$,
set magnitudes below $10^{-12}$ to zero, and save the resulting
float32 $[32,1]$ array as the authoritative candidate.
All subsequent rendering uses this saved array.
For ParaView, we compile its decoded curve into a piecewise-linear
opacity map, starting with 512 uniform control points and doubling to
at most 2048. The maximum opacity approximation error must be at most
$10^{-4}$ on a check grid comprising 8193 uniform samples and all
knots. This is a measured grid error, not a continuous error bound.
We record both the proposal-fitting error and the rendering-approximation
error; neither establishes semantic acceptance.

\section{Data, Training, and Sampling Details}
\label{supp:training_sampling}

\subsection{Training Configuration}
\label{supp:training_configuration}

Only the language encoder uses pretrained weights; all trainable modules
are initialized from scratch. The additional settings omitted from the
main text are listed below.
\begin{center}
\small
\setlength{\tabcolsep}{4pt}
\renewcommand{\arraystretch}{1.12}
\begin{tabular}{@{}ll@{}}
\toprule
Setting & Value \\
\midrule
Optimizer & AdamW~\cite{Loshchilov2019AdamW} \\
$(\beta_1,\beta_2)$; $\epsilon$ & $(0.9,0.999)$; $10^{-8}$ \\
Weight decay & $0.01$ \\
Peak / minimum learning rate & $1.5\!\times\!10^{-4}$ / $1.5\!\times\!10^{-5}$ \\
Learning-rate schedule & 20-update warmup, cosine decay \\
Batch size per GPU & 4 \\
Training epochs & 2,000 \\
Gradient norm clipping & 1.0 \\
EMA decay & 0.99 \\
Training seed & 42 \\
Sampling seed & 2026 \\
Shuffle seed & 20261028 \\
Precision & FP32 \\
Diffusion steps; schedule & 1000; cosine \\
$\varepsilon_{\mathrm{num}}$ in \cref{eq:curve_error_terms} & $10^{-12}$ \\
\midrule
$\operatorname{MLP}_H$, $\operatorname{MLP}_P$ & $3\to128\to128$ \\
$\operatorname{MLP}_A$ & $5\to128\to128$ \\
Spatial feature projection & $512\to128$ \\
\bottomrule
\end{tabular}
\end{center}
Training uses a batch size of 4 per GPU, giving a global batch size of 12
across three GPUs. Losses are averaged over the global batch, and no
gradient accumulation is used.

Each MLP has two affine layers with GELU between them.
The spatial projection is a single affine layer.
The fusion encoder uses pre-layer normalization, GELU feed-forward
layers of width 512, and a final LayerNorm.

Each epoch visits every training pair once in shuffled order.
Diffusion timesteps are sampled uniformly from $\{0,\ldots,999\}$,
independently for each pair. Curve losses have equal weight at all
timesteps and are averaged over the batch after per-sample normalization.
We use neither scalar augmentation nor image-space supervision.

For the cosine noise schedule~\cite{Nichol2021ImprovedDDPM}, let $T=1000$
and $q(u)=\cos^2\!\left(\frac{u+0.008}{1.008}\frac{\pi}{2}\right)$.
For $t=0,\ldots,T-1$, we use
\begin{equation}
\begin{aligned}
    \beta_t&=\operatorname{clip}\!\left(
        1-\frac{q((t+1)/T)}{q(t/T)},10^{-8},0.999\right),\\
    \bar a_t&=\prod_{j=0}^{t}(1-\beta_j).
\end{aligned}
\label{eq:supp_noise_schedule}
\end{equation}

\subsection{Sampling Implementation}
\label{supp:sampling_implementation}

For $N>1$ denoiser evaluations, the DDIM time indices are
$t_i=\operatorname{round}(999(1-i/(N-1)))$,
$i=0,\ldots,N-1$, with rounding to the nearest integer.
The default is $N=50$; \cref{tab:regression_ablation} evaluates
$N\in\{1,20,50,70,100\}$.
For $N=1$, the only index is $t_0=999$.
We use $\eta=0$ and no classifier-free guidance.
At each index $t$, the predicted clean state is clipped to
$\widetilde x_0=\operatorname{clip}(\hat x_0,-1,1)$.
For the next index $t'<t$, we recompute the noise direction from this
clipped estimate and update
\begin{equation}
\begin{aligned}
    \hat\epsilon_t
      &=\frac{x_t-\sqrt{\bar a_t}\,\widetilde x_0}
              {\sqrt{1-\bar a_t}},\\
    x_{t'}
      &=\sqrt{\bar a_{t'}}\,\widetilde x_0
        +\sqrt{1-\bar a_{t'}}\,\hat\epsilon_t.
\end{aligned}
\label{eq:supp_ddim_update}
\end{equation}
After the last evaluation, setting the next cumulative signal factor to
one returns $\widetilde x_0$. For $N=1$, this is the clipped clean-state
prediction from the initial Gaussian noise at $t=999$.
The condition memory and aligned histogram embeddings are computed
once per volume--intent pair and reused throughout sampling.
For quantitative conditioning ablations and \cref{tab:regression_ablation},
each generation resets the sampling seed to 2026 and produces one
candidate without reranking. All step counts thus share the same initial
Gaussian noise for each pair, with no additional noise during sampling
($\eta=0$).
The exported opacity LUT evaluates the decoded curve at 1024 uniformly
spaced scalar values including both endpoints.
For the latency measurements in \cref{tab:inference_cost}, inference runs
on a single A100 in FP32, processing one
volume--intent pair and generating one TF per request.

\subsection{Data Construction Settings}
\label{supp:data_construction_settings}

\paragraph{Volume preprocessing.}
Given an input grid with axis sizes $N_i$ and spacings $s_i$, we
center the domain and normalize its axis lengths to
$\ell_i=L_i/\max_j L_j$, where $L_i=(N_i-1)s_i$.
A reference spacing of $1/127$ defines the resampling sizes $M_i$
and the voxel budget $B(V)$:
\[
    M_i=\lfloor127\ell_i+10^{-10}\rfloor+1,\qquad
    B(V)=\prod_{i=1}^{3}M_i\le128^3.
\]
An already isotropic grid within this budget retains its original
sampling. Otherwise, we center an $M_1\times M_2\times M_3$ grid
at isotropic spacing $h_{\mathrm{out}}=\min_{i:M_i>1}\ell_i/(M_i-1)$,
the largest spacing that fits the grid inside the normalized domain.
Downsampling applies Gaussian anti-aliasing before
linear interpolation. Finally, scalar values are min--max normalized
per volume. ResNet directly receives the saved variable-size volumes;
$4^3=64$ is the number of tokens after adaptive pooling of its feature
map.

\paragraph{Rendering and search.}
For VLTFDataset construction, we render volumes in ParaView 5.12.1
with a volume-specific center and radius and a $35^\circ$ vertical field of view.
During search, four low-resolution design views at $192\times192$
provide visual feedback for the agent to refine and select a TF.
The selected teacher TF is then frozen and rendered from all six
predefined views at $384\times384$, preserving the camera positions,
orientations, and field of view while scaling the intrinsics accordingly.
A VLM reviewer assesses the formal renderings to determine whether
the frozen teacher is admitted as a training label.

The rendering configuration fixes a white background, shaded composite
volume rendering, ambient/diffuse/specular coefficients of
$0.25/0.75/0$, and opacity reference distance
$d_{\mathrm{ref}}=0.013638195335188008$ in normalized world units.
Medical RGB is constant at $(0.38,0.38,0.38)$; scientific data uses
the frozen batlow RGB table with piecewise-linear interpolation.
Color, lighting, and opacity reference distance are shared between
search and formal rendering and are not optimized by the agent.

The controller can propose and render candidates, inspect existing
images, request independent review, or finish with an explicit teacher
selection. The archived medical batches allow at most 24 controller
actions and 48 candidates per volume; scientific batches allow 12 and
24, respectively. These are total resource ceilings across intents,
not prescribed numbers of proposals or optimization rounds per intent.
The last action must finish using already reviewed candidates; without
a valid finish, the run reports an error rather than selecting a fallback.
Early termination and zero-teacher intents are allowed.

For both medical and scientific data construction, we use GPT-6.1 Sol
with \emph{high} reasoning effort.
Medical segmentation statistics and annotated slices support intent
planning. The full scalar CT is used for rendering, training, and
inference; no target segmentation mask is provided to the model.

\begin{table*}[t]
    \centering
    \caption{\textbf{Direct regression and DDIM sampling steps.}
    Each predictor returns one TF per test pair. We report mean errors
    relative to the teacher in coefficient space ($X$) and on the decoded
    opacity curve ($H$, $F$) across the combined medical and scientific
    test sets. Latency on one A100 includes condition encoding and TF export.
    Within each domain, all DDIM step counts use the same trained VLTF model.}
    \label{tab:regression_ablation}
    \small
    \setlength{\tabcolsep}{5pt}
    \begin{tabular*}{\textwidth}{@{\extracolsep{\fill}}lrrrrr@{}}
        \toprule
        Predictor & $X\downarrow$ & $H\downarrow$ & $F\downarrow$
          & Time/task (s) $\downarrow$ & Trainable params. \\
        \midrule
        Direct-MLP & 0.072241 & 0.005641 & 0.026599 & 0.095 & 33,956,801 \\
        Direct-Transformer & 0.070998 & 0.005381 & 0.026432 & 0.101 & 34,966,593 \\
        VLTF --- DDIM 50 steps (default) & 0.059786 & 0.005157 & 0.025191 & 0.453 & 34,966,593 \\
        \midrule
        VLTF --- DDIM 1 step & 0.087578 & 0.006193 & 0.034649 & 0.091 & 34,966,593 \\
        VLTF --- DDIM 20 steps & 0.063137 & 0.005221 & 0.025974 & 0.223 & 34,966,593 \\
        VLTF --- DDIM 70 steps & 0.059625 & 0.005151 & 0.025156 & 0.616 & 34,966,593 \\
        VLTF --- DDIM 100 steps & 0.059601 & 0.005150 & 0.025150 & 0.841 & 34,966,593 \\
        \bottomrule
    \end{tabular*}
\end{table*}

\subsection{Conditioning Ablation Protocol}
\label{supp:conditioning_ablation_protocol}

All conditioning variants in \cref{tab:component_ablation} are trained
independently from scratch using Full's training configuration
(\cref{supp:training_configuration}), including the data split, training
budget, optimizer, learning-rate schedule, loss weights, and EMA settings.
The pretrained language encoder remains frozen in every variant.
Results are averaged over the combined medical and scientific test sets.
Evaluation uses the same test pairs, final EMA checkpoints, 50-step DDIM
sampling, and one generated TF per pair without reranking
(\cref{supp:sampling_implementation}).
The variants differ only in the conditioning changes described in the
main text.

\paragraph{Shuffled support features.}
We apply non-identity permutations during both training and inference,
replacing $A_k(V)$ with $A_{\pi(k)}(V)$ while leaving $P_k$, global
histogram tokens, and teacher coefficients unchanged.
During training, we resample the permutation for each triplet presentation.
At inference, we use a deterministic permutation derived from the volume
and mask content hashes, fixed across intents, candidates, and denoising
steps. Individual coefficients may remain in place.

\subsection{Direct Regression and Sampling Steps}
\label{supp:regression_ablation}

\Cref{tab:regression_ablation} compares two single-pass regressors with
default 50-step VLTF and varies the DDIM budget of the same Full model.

\paragraph{Predictors.}
All predictors share the conditioning architecture, fixed RGB maps,
data split, and training configuration (\cref{supp:training_configuration}).
Each is trained independently with a frozen language encoder and
evaluated at its final EMA checkpoint. For coefficient $k$,
Direct-MLP combines the mean of valid condition tokens $\bar m$, basis
position $P_k$, and local histogram embedding $A_k(V)$:
\begin{equation}
\begin{aligned}
    \hat x_{0,k}&=g_\phi\!\left([\bar m,P_k,A_k(V)]\right),\\
    \hat C_k&=\operatorname{clip}\!\left((\hat x_{0,k}+1)/2,0,1\right).
\end{aligned}
\label{eq:supp_direct_regression}
\end{equation}
A shared $384\to512\to1$ MLP with GELU predicts each coefficient.
Direct-Transformer uses VLTF's four-block denoiser in one pass, with
state and timestep fixed at zero during training and inference.
Both regressors optimize the coefficient and curve losses in
\cref{eq:training_objective} on their clean-state predictions with
$\lambda_{\mathrm c}=0.1$.

\paragraph{Evaluation.}
Errors are averaged over the combined medical and scientific test sets.
$X$ is the MSE between final
signed states $2\hat C-1$ and $2C^*-1$. $H$ and $F$ are the
histogram-weighted absolute opacity errors in \cref{eq:curve_error_terms},
with $F$ restricted to teacher opacity above $10^{-4}$ and renormalized
weights. Mean task latency on one A100 includes loading preprocessed inputs,
condition encoding, and TF export, with GPU synchronization at both
boundaries; one-time initialization and evaluation rendering are excluded.

\paragraph{Direct regression versus diffusion.}
Direct-Transformer reduces all three errors relative to Direct-MLP and
takes 6\,ms longer per task. With the same trainable parameter count as
Direct-Transformer, 50-step VLTF reduces $X$ by 15.8\%, $H$ by 4.2\%,
and $F$ by 4.7\%. Mean latency increases from 0.101 to 0.453\,s per task.

\paragraph{Effect of sampling steps.}
One-step VLTF takes 0.091\,s, comparable to direct regression, and
has the highest errors. At 20 steps (0.223\,s), all three errors are
lower than those of both regressors. Using 50 steps reduces $X$ by a
further 5.3\%. Doubling to 100 steps reduces each error by less than
0.4\% and raises latency to 0.841\,s, motivating the 50-step default.

\section{Additional Visualizations}
\label{app:additional_gallery}

\subsection{Agentic Construction of VLTFDataset}
\label{supp:agent_reasoning}

\begin{figure*}[p]
    \centering
    \includegraphics[page=1,width=\textwidth]{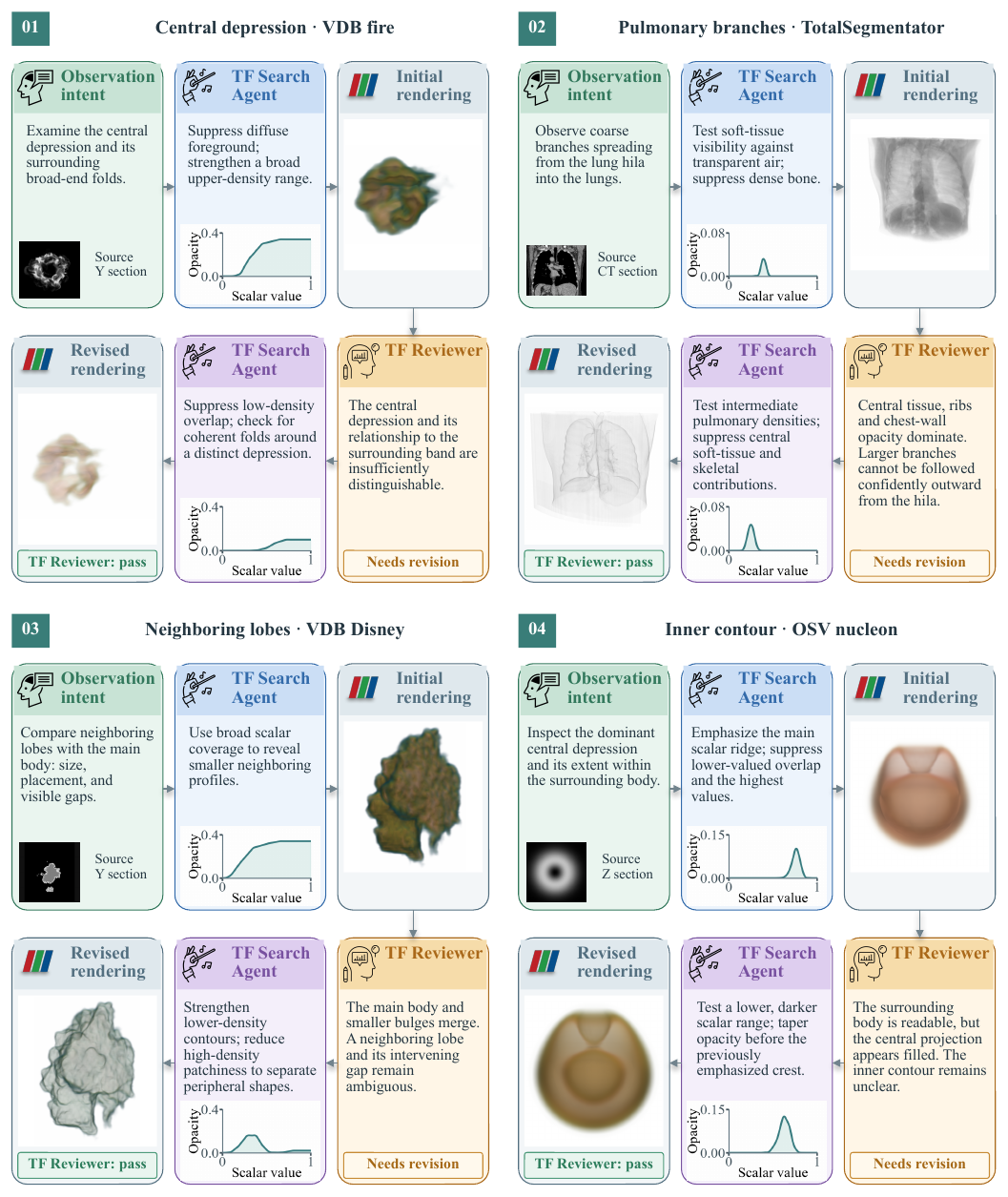}
    \caption{\textbf{Intent-dependent TF refinement during VLTFDataset construction.}
    Selected before-and-after examples illustrate how the TF Search Agent adjusts TFs for different observation intents, using feedback from the TF Reviewer to improve target visibility and preserve relevant context.}
    \label{fig:dataset_agent_short_cases}
\end{figure*}

\begin{figure*}[p]
    \centering
    \includegraphics[page=2,width=\textwidth]{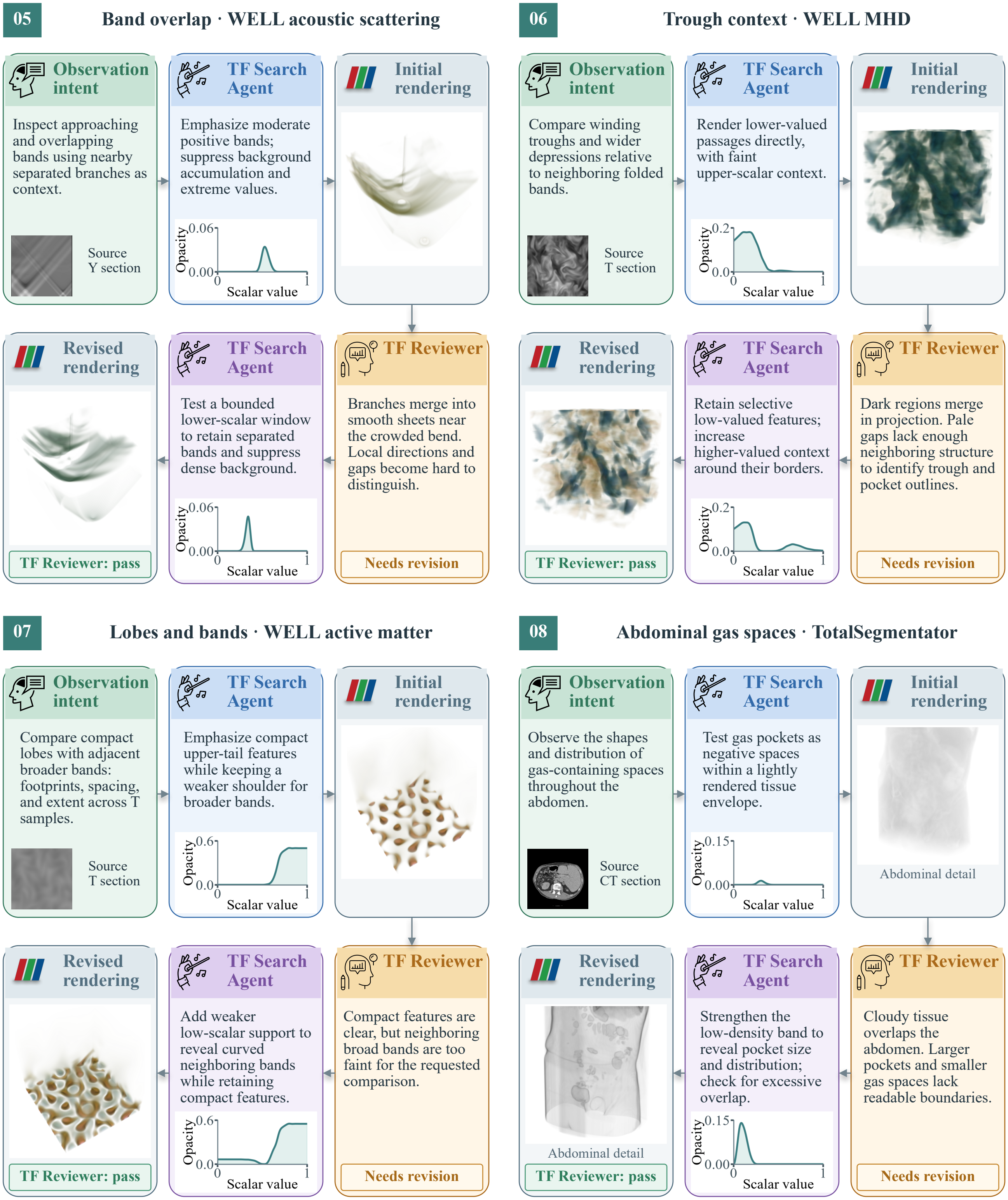}
    \caption{\textbf{Intent-dependent TF refinement during VLTFDataset construction.}
    Diverse observation intents for scientific and medical volumes lead to different adjustments of target visibility and surrounding context.}
    \label{fig:dataset_agent_short_cases_continued}
\end{figure*}

\begin{figure*}[p]
    \centering
    \includegraphics[page=3,width=\textwidth]{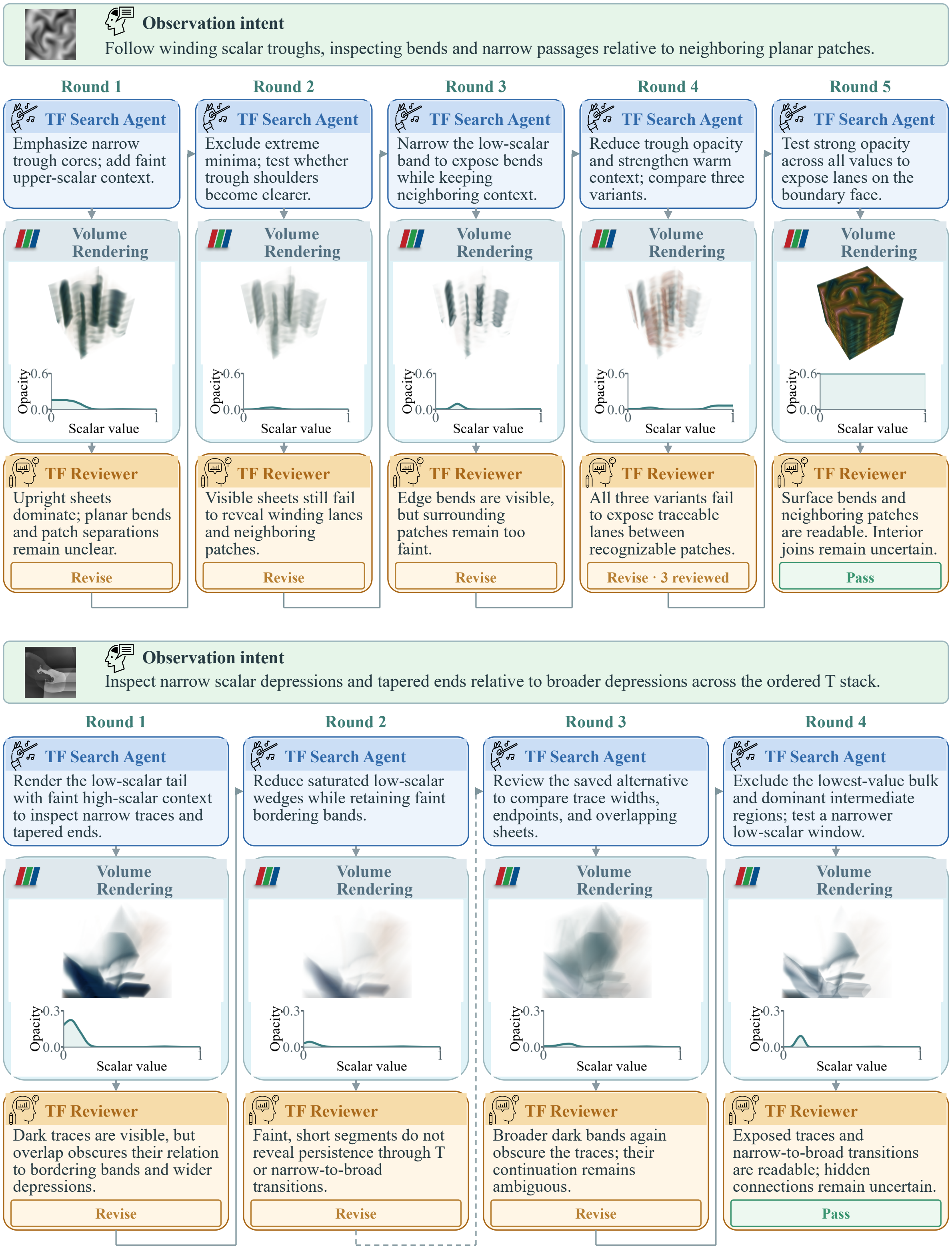}
    \caption{\textbf{Agent decision-making during VLTFDataset construction.}
    Each row follows one observation intent; columns show successive review rounds.
    The TF Search Agent refines TFs using rendered evidence and feedback from the TF Reviewer, with one representative candidate shown per round.}
    \label{fig:dataset_agent_long_cases}
\end{figure*}

\Cref{fig:dataset_agent_short_cases,fig:dataset_agent_short_cases_continued}
show before-and-after TF refinements following intent planning
(\cref{sec:agentic_teachers}); \cref{fig:dataset_agent_long_cases} shows
review rounds for fixed intents, with one representative candidate per
round. Blue and purple cards denote the same TF Search Agent's proposals
and revisions. Condensed rationales and feedback come from recorded
searches. Renderings use fitted B-spline TFs. Pass labels report TF
Reviewer decisions during search; formal teacher admission follows
\cref{supp:data_construction_settings}.

\subsection{Conditional TF Generation with VLTF}
\label{supp:generative_model_visualizations}

\begin{figure*}[p]
    \centering
    \includegraphics[page=1,width=\textwidth,height=0.91\textheight,keepaspectratio]{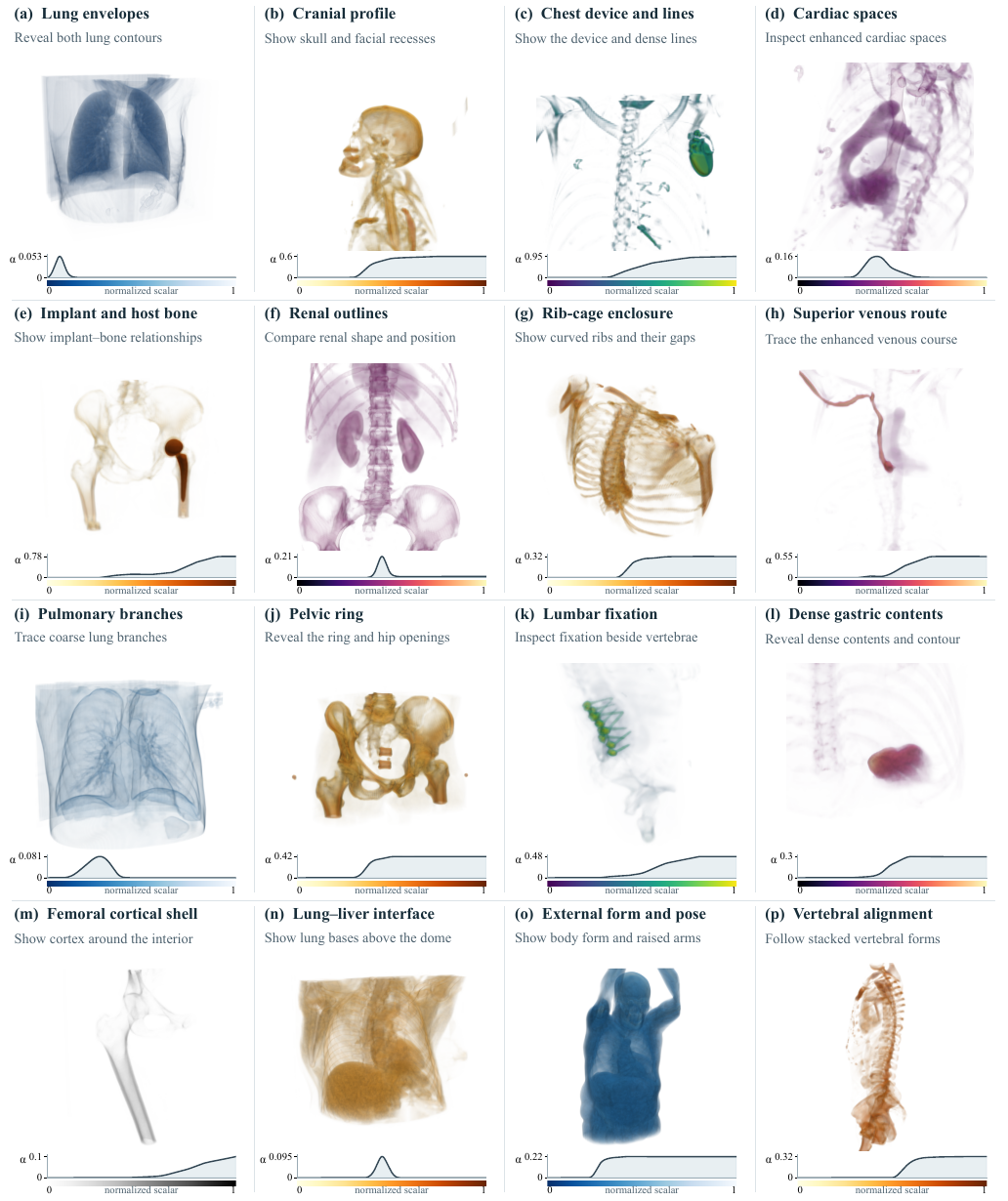}
    \caption{\textbf{VLTF predictions on medical CT volumes from the test set.}
    Each panel shows an anatomical observation intent, the predicted opacity TF,
    and the resulting rendering.}
    \label{fig:medical_training_gallery}
\end{figure*}

\begin{figure*}[p]
    \centering
    \includegraphics[page=1,width=\textwidth,height=0.91\textheight,keepaspectratio]{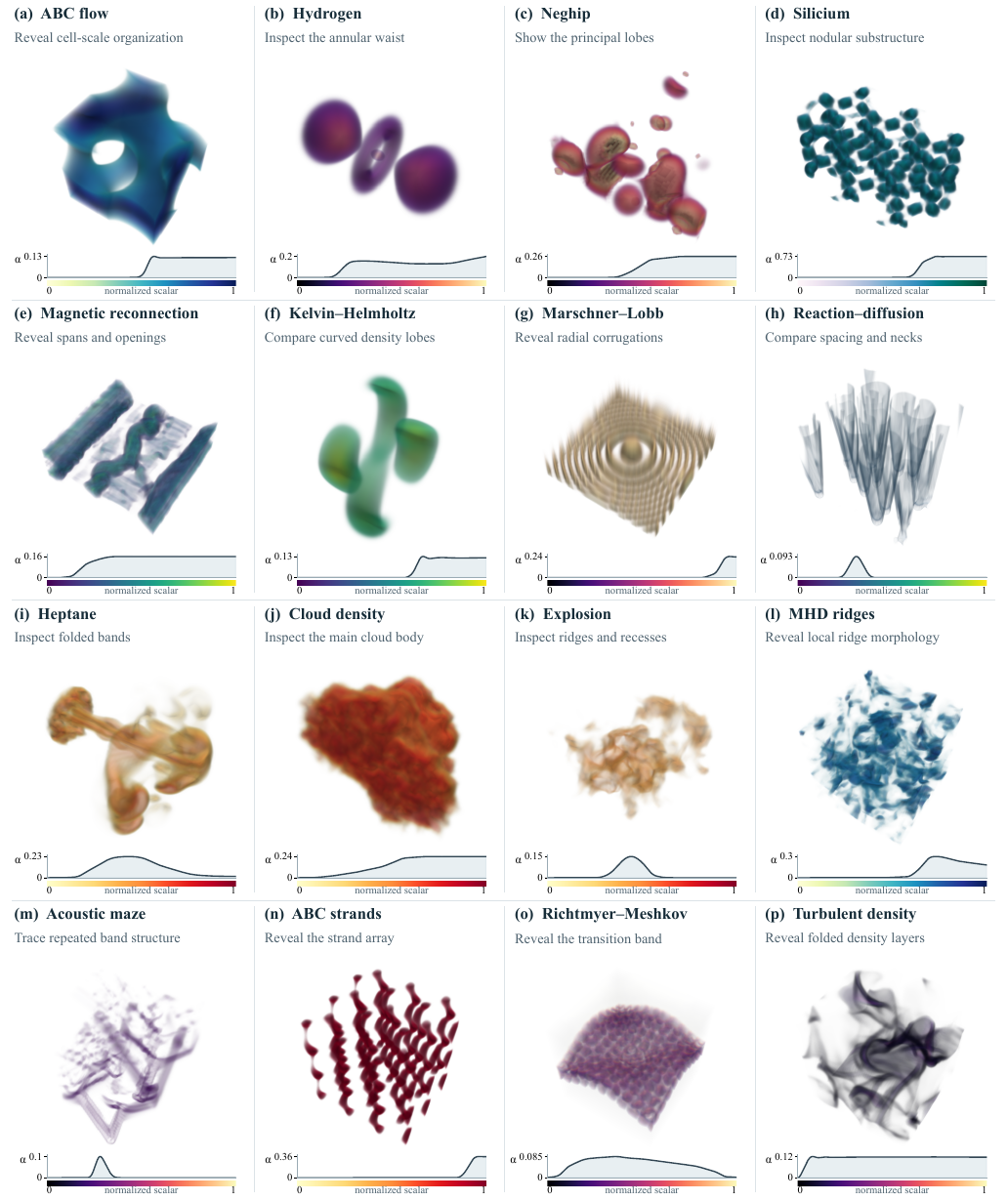}
    \caption{\textbf{VLTF predictions on scientific volumes from the test set.}
    The curve beneath each rendering shows the opacity TF predicted for the indicated intent.}
    \label{fig:scientific_training_gallery}
\end{figure*}

\Cref{fig:medical_training_gallery,fig:medical_training_gallery_continued,fig:scientific_training_gallery,fig:scientific_training_gallery_continued}
show VLTF predictions on test volumes selected retrospectively for
readability and diversity. Each panel shows a short intent, the first
sampled TF, its rendering, and a scalar color bar. Views, crops, and
RGB maps are chosen for display. Scalars are normalized per volume,
and opacity axes and display scales vary by panel.

\begin{figure*}[p]
    \centering
    \includegraphics[page=2,width=\textwidth,height=0.91\textheight,keepaspectratio]{figures/medical-nn-train-gallery-2pages-4x4-v2.pdf}
    \caption{\textbf{VLTF predictions on medical CT volumes from the test set.}
    Each panel shows an anatomical observation intent, the predicted opacity TF,
    and the resulting rendering.}
    \label{fig:medical_training_gallery_continued}
\end{figure*}

\begin{figure*}[p]
    \centering
    \includegraphics[page=2,width=\textwidth,height=0.91\textheight,keepaspectratio]{figures/scientific-nn-train-gallery-2pages-4x4-v1.pdf}
    \caption{\textbf{VLTF predictions on scientific volumes from the test set.}
    The curve beneath each rendering shows the opacity TF predicted for the indicated intent.}
    \label{fig:scientific_training_gallery_continued}
\end{figure*}

\end{document}